\pdfoutput=1
\documentclass[prd,twocolumn,nofootinbib,superscriptaddress,amsmath,amssymb,eqsecnum]{revtex4-1}
\usepackage[utf8]{inputenc}
\usepackage[T1]{fontenc}
\usepackage{mathtools}
\usepackage{graphics}
\usepackage{graphicx}
\usepackage{dcolumn}
\usepackage{bm}
\usepackage{dsfont} 
\usepackage{amsmath,amssymb}
\usepackage{hyperref}
\usepackage{tabularx}
\usepackage{epstopdf}
\usepackage{tensor}
\usepackage{mathrsfs}
\usepackage[normalem]{ulem}
\usepackage[usenames]{color}
\hypersetup{
    colorlinks=true,
    linkcolor=blue,
    filecolor=magenta,      
    urlcolor=blue,
    citecolor=blue
}
\usepackage[dvipsnames]{xcolor}
\usepackage{mathrsfs}
\usepackage{microtype}
\usepackage{comment}
\usepackage{float}
\usepackage{multirow}

\def\be{\begin{equation}}
\def\ee{\end{equation}}

\newcommand\lb{\left(}
\newcommand\rb{\right)}
\newcommand\ba{\begin{eqnarray}}
\newcommand\ea{\end{eqnarray}}
\newcommand\bw{\begin{widetext}}
\newcommand\ew{\end{widetext}}

\newcommand{\m}{\mathcal}
\newcommand{\mrm}{\mathrm}

\newcommand{\slmw}[1]{{#1}_{lm\omega}}

\newcommand{\hh}{{\mbox{\tiny HH}}}

\newcommand{\gH}{g_{\scriptscriptstyle\mathrm{H}}}
\newcommand{\gB}{g_{\scriptscriptstyle\mathrm{B}}}

\begin{document}
\title{Probing beyond-Kerr spacetimes with gravitational waves from extreme mass-ratio inspirals}
\date{\today}
\begin{abstract}
Extreme mass-ratio inspirals are key sources for the future space-based gravitational-wave detector LISA. They offer a unique opportunity to probe the geometry around supermassive black holes, which enables tests of beyond-Kerr black hole models. For such tests, a theory-agnostic approach is advantageous as it allows one to investigate multiple black hole models simultaneously in a single framework. In this work, we study a parametrized beyond-Kerr spacetime that is asymptotically flat, preserves Kerr symmetries, and can be mapped to several known black hole spacetimes in the literature. Black hole perturbation equations for the parameterized beyond-Kerr spacetime admit radial and angular separability, leading to Teukolsky-like equations. We generalize the Sasaki–Nakamura formulation to such a spacetime to recast the radial perturbation equation into one with a short-range potential, and calculate energy fluxes through the horizon and at infinity. We then implement such fluxes to evolve adiabatic inspirals and compute the accumulated gravitational-wave dephasing relative to Kerr. Requiring a one-radian dephasing as a threshold for detectability, we derive projected constraints on several beyond-Kerr black hole spacetime models, namely braneworld, Bardeen, Hayward, and Ghosh black holes. We find that these projected bounds are typically one to three orders of magnitude stronger than existing bounds from radio, X-ray, and gravitational-wave observations. These results demonstrate the strong potential of LISA to probe deviations from Kerr through observations of extreme-mass-ratio inspirals.  %
\end{abstract}

\author{Shammi Tahura}
\email{stahura@unc.edu}
\affiliation{Department of Physics and Astronomy, University of North Carolina at Chapel Hill, Chapel Hill, North Carolina 27599}
\affiliation{Department of Physics and Astronomy, University of Iowa, Iowa City, Iowa 52242}
\author{Asad Mahdi}
\affiliation{Department of Physics, Aix-Marseille Universit\'e, Marseille 13331, France}
\affiliation{UFR de Physique, Universit\'e Paris Cit\'e, Paris 75013, France}
\author{Kent Yagi}
\affiliation{Department of Physics and Astronomy, University of Virginia, Charlottesville, Virginia 22904}

\maketitle
\section{Introduction}
\label{sec:intro}
The discovery of gravitational waves (GWs) from a binary black hole (BH) merger by the LIGO--Virgo Collaboration in 2015, followed by the detection of a binary neutron star merger in 2017, ushered in the era of GW and multi-messenger astronomy~\cite{Abbott:2016blz,TheLIGOScientific:2017qsa}. To date, the LIGO--Virgo--KAGRA Collaboration has reported the detection of nearly 400 GW events~\cite{LIGOScientific:2018mvr,Abbott:2020niy,LIGOScientific:2021usb,LIGOScientific:2021djp,LIGOScientific:2025slb,LIGOScientific:2026wfs}. These observations enable tests of General Relativity (GR) in the strong-field, highly dynamical regime of gravity, which is difficult to access through other astrophysical observations~\cite{TheLIGOScientific:2016src,Yunes:2016jcc,Berti:2018cxi,Berti:2018vdi,LIGOScientific:2018dkp,LIGOScientific:2019fpa,LIGOScientific:2021sio,Yunes:2025xwp,LIGOScientific:2026wpt,LIGOScientific:2026oim}. 

The Laser Interferometer Space Antenna (LISA), scheduled for launch in the mid-2030s, will probe GWs at frequencies much lower than those accessible to ground-based detectors~\cite{Baker:2019nia,LISA:2024hlh} and is expected to provide unprecedented opportunities for precision tests of gravity~\cite{Berti:2004bd,Yagi:2009zm,Gair:2012nm,Barausse:2020rsu,LISA:2022kgy}. Among the most promising sources for LISA are extreme-mass-ratio inspirals (EMRIs), in which a compact secondary object spirals into a much more massive primary BH. In contrast to comparable-mass binaries, radiation-reaction effects in EMRIs are relatively weak, allowing the secondary object to orbit the primary many times until it reaches the innermost stable circular orbit. This feature makes EMRIs ideal probes of the geometry of the primary BH spacetime. GWs from EMRIs are powerful tools for testing the nature of gravity and BHs, including their no-hair properties~\cite{Ryan:1995wh,Ryan:1997hg,Glampedakis:2005cf,Barack:2006pq,Babak:2017tow,Cardenas-Avendano:2024mqp}.

Rather than focusing on specific theories or exact BH solutions, one can probe BH spacetimes more efficiently through a model-independent framework. One way to achieve this is to employ parameterized BH spacetimes, in which deviations from the GR BH solutions (Schwarzschild or Kerr) are described in a generic manner. Such deviations can subsequently be mapped onto BH solutions arising in specific alternative theories of gravity. A variety of such parameterized spacetimes have been proposed~\cite{Collins:2004ex,vigelandhughes,Vigeland:2010xe,Vigeland:2011ji,Glampedakis:2005cf,Johannsen:2011dh,Johannsen:2015pca,Carson:2020dez,Papadopoulos:2018nvd,Papadopoulos:2020kxu,Chen:2020aix,Rezzolla:2014mua,Konoplya:2016jvv,Konoplya:2018arm,Konoplya:2020hyk,Junior:2020lya,Delaporte:2022acp,Baines:2023dhq}. In this work, we focus on parameterizations that preserve the Killing symmetries of the Kerr spacetime (hereafter referred to as \emph{Kerr symmetries}), such that a Carter-like constant exists and the Hamilton--Jacobi equations remain separable. The first non-Ricci-flat parameterized Kerr (PK) spacetime was constructed by Vigeland, Yunes, and Stein~\cite{Vigeland:2011ji} by imposing Kerr symmetries perturbatively. Johannsen~\cite{Johannsen:2015pca} subsequently extended this framework by allowing deviations from Kerr to be treated exactly. Johannsen's metric contains several arbitrary functions of the radial coordinate. Carson and Yagi~\cite{Carson:2020dez} further generalized the construction by introducing an additional arbitrary function. These arbitrary functions are typically expanded as series (e.g., about spatial infinity), with the expansion coefficients serving as deviation parameters. 

Yagi \emph{et al.}~\cite{Yagi:2023eap} later pointed out that the original formulation~\cite{Johannsen:2015pca,Carson:2020dez} exhibits pathological behavior. Specifically, the spacetime metric can become singular outside the event horizon when the series expansions of the arbitrary functions are truncated at finite order. This issue was resolved in the refined parameterized Kerr spacetime developed in~\cite{Yagi:2023eap}, where the arbitrary functions were redefined to eliminate such pathologies. The resulting framework can be mapped onto a variety of known BH solutions, including braneworld~\cite{Aliev:2005bi}, Hayward~\cite{Hayward:2005gi}, Bardeen~\cite{Bardeen_proceedings}, Ghosh~\cite{Ghosh:2014pba}, Kalb--Ramond~\cite{Kumar:2020hgm}, and Kerr--Sen~\cite{Sen:1992ua} BHs. See Refs.~\cite{Papadopoulos:2018nvd,Papadopoulos:2020kxu,Konoplya:2018arm,Junior:2020lya,Chen:2020aix,Delaporte:2022acp} for other related studies of parameterized BH spacetimes that preserve Kerr symmetries. 

In this paper, we investigate the refined PK spacetime of Ref.~\cite{Yagi:2023eap} using GWs from EMRIs. In particular, we focus on a restricted class of the original refined PK spacetime that preserves the Petrov class as type D. A related analysis was performed by Kumar \emph{et al.}~\cite{Kumar:2024utz}, who derived non-Kerr corrections to GW fluxes, orbital evolution, and the GW phase within a post-Newtonian framework. Since the post-Newtonian approximation may break down in the strong-field regime relevant for EMRIs, we instead construct gravitational waveforms within a modified Teukolsky formalism~\cite{Guo:2023wtx,Guo:2024bqe}. Our approach resembles the work of~\cite{Rahman:2022fay,Zi:2024dpi,Kumar:2025njz,Kumar:2025jsi}, who generated EMRI waveforms for braneworld BHs (including Kumar \emph{et al.}~\cite{Kumar:2025jsi} that studies EMRI waveforms for rotating braneworld BHs using a modified Teukolsky framework~\cite{Guo:2023wtx}), which constitute a specific realization of the parameterized spacetime with Kerr symmetries considered in Refs.~\cite{Johannsen:2015pca,Carson:2020dez,Yagi:2023eap}. See~\cite{Gair:2011ym,Xin:2018urr,Destounis:2020kss,AbhishekChowdhuri:2023gvu,Zou:2025fsg} for other works on probing PK spacetimes with EMRIs.

In general, deviations of EMRI waveforms from their GR counterparts can arise from modifications to both the background BH spacetime and the perturbed field equations. Because PK spacetimes are not derived from a specific set of field equations, one is limited to incorporating only corrections associated with the background geometry. Nevertheless, this approximation can be justified in certain scenarios. For example, Kerr-Newman BH perturbations under the Dudley-Finley approximation~\cite{Dudley:1977zz,Dudley:1978vd} decouple metric and electromagnetic perturbations by freezing one while evolving the other. This approximation is known to reproduce the quasi-normal mode frequencies obtained from full calculations with a typical error of 10\%~\cite{Berti:2005eb,Saha:2025nsg}. Watarai \emph{et al}.~\cite{Watarai:2025bid} constructed inspiral-transition-plunge gravitational waveforms for a small body orbiting a Kerr-Newman BH within this approximation.

For the braneworld model, whose BH solutions belong to the PK class studied here, the Einstein equations receive corrections from nonlinear stress--energy terms and from the projection of the bulk Weyl tensor onto the brane~\cite{Shiromizu:1999wj}. In Refs.~\cite{Rahman:2022fay,Zi:2024dpi,Kumar:2025njz}, perturbations to the former were neglected under the assumption that the tidal charge of the background BH is small, while perturbations to the latter were neglected by assuming that the matter energy density on the brane is much smaller than the brane tension. Consequently, the perturbed field equations were approximated by the standard perturbed Einstein equations, and the modification to the EMRI waveform came solely from deviations of the background spacetime from the Kerr geometry. 

A similar approach was adopted in Ref.~\cite{Wu:2025obg}, where corrections to quasinormal-mode frequencies were computed for the PK spacetime of Johannsen and Psaltis~\cite{Johannsen:2011dh} using the modified Teukolsky framework developed in~\cite{Hussain:2022ins,Li:2022pcy}. The authors justified neglecting corrections to the field equations by drawing an analogy with the Cowling approximation in stellar pulsation theory~\cite{Cowling:1941nqk}, in which quasinormal-mode frequencies can be estimated by freezing metric perturbations and allowing only matter perturbations to evolve. 

We now give a brief overview of the methodology of our work developed in this paper. The restricted type-D PK metric considered in this paper has the same form as the metric considered in Ref.~\cite{Guo:2023wtx}. This reference derives a master Teukolsky-like equation for such a metric, which is separated into radial and angular sectors under appropriate gauge conditions. The radial equation contains deviations from Kerr, while the angular equation remains the same, i.e., an eigenvalue equation of spin-weighted spheroidal harmonics. We use these decoupled equations to solve for equatorial quasicircular EMRIs. We study properties of the solution to the radial equation near the horizon and infinity. Similar to the Kerr case, the modified radial equation contains a long-range potential, which we convert to a short-range potential via the Sasaki--Nakamura (SN) formalism~\cite{Sasaki:1981sx,Hughes:2000pf} to ensure numerical accuracy. Using the solutions to the radial and angular equations, we compute the energy fluxes at infinity and through the horizon. Our calculation of the horizon flux generalizes the one in Ref.~\cite{Teukolsky:1974yv}, which is based on the change in the BH horizon area. The fluxes are then used to compute the GW phase. We compute GW phases by keeping the leading, non-vanishing PK parameter for several example BH spacetimes and find constraints by imposing the GW dephasing from the Kerr case be smaller than 1 radian. 

\begin{figure}
\includegraphics[width=\columnwidth]{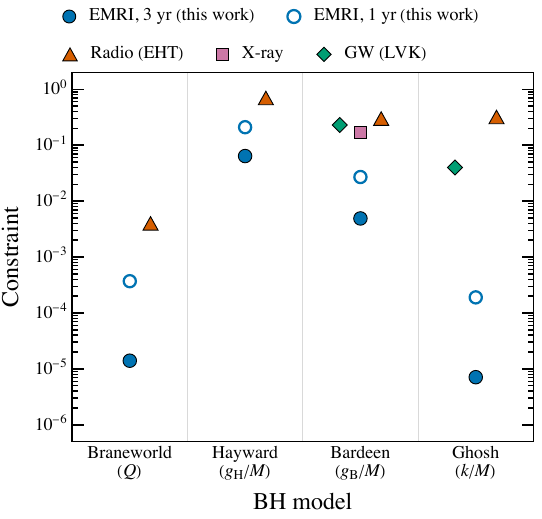}
\caption{Comparison of the projected EMRI bounds on various beyond-Kerr BH models against existing bounds. The vertical axis shows the upper bound on the dimensionless non-Kerr parameter of each model, listed below the name of the model on the horizontal axis.  EMRI bounds are derived by assuming primary BH's mass and dimensionless spin of $10^6M_\odot$ and 0.1 resepectively, secondary BH's mass of $30M_\odot$, and a three-year (filled circles) or one-year (open circles) observation with LISA.  
 Existing bounds come from BH images with radio observations through the Event Horizon Telescope (EHT)~\cite{Neves:2020doc,Kumar:2020yem,EventHorizonTelescope:2022xqj,Vagnozzi:2022moj,EventHorizonTelescope:2020qrl}, thermal X-ray spectra of accretion disks~\cite{Bambi:2014nta}, and GWs from binary BH mergers detected by the LIGO-Virgo-KAGRA (LVK) Collaboration~\cite{Das:2026lnk}.
 }
\label{fig:bounds_summary}
\end{figure}

Figure~\ref{fig:bounds_summary} compares the projected bounds on the example BH spacetimes from GW observations of EMRIs with LISA
against existing bounds. The existing bounds come from observations of BH images with radio telescopes~\cite{EventHorizonTelescope:2022xqj,Vagnozzi:2022moj,EventHorizonTelescope:2020qrl}, thermal spectra of accretion disks in X-rays~\cite{Bambi:2014nta}, and GWs from binary BH mergers~\cite{Das:2026lnk}. 
We find that the EMRI bounds are generally one to three orders of magnitude stronger than the existing bounds. These results demonstrate the strong potential of LISA to probe deviations from Kerr.

The rest of the paper is organized as follows. In Sec.~\ref{sec:PK}, we review the refined parametrized Kerr metric and its restricted Petrov type~D class. Section~\ref{sec:orbital_motion} describes the geodesic motion of the secondary, with a focus on circular equatorial orbits. In Sec.~\ref{sec:teuk_formalism}, we present the modified Teukolsky equation and use the SN formalism to solve the equation. We compute the energy fluxes at infinity and through the horizon in Sec.~\ref{sec:fluxes}. Section~\ref{sec:phase} uses the fluxes to compute adiabatic inspirals and derives constraints on the example BHs from the GW dephasing. We summarize our results and discuss future directions in Sec.~\ref{sec:conclusions}. We defer lengthier derivations, supplementary discussions, and numerical checks to the appendices. Throughout this paper, we use geometrized units with $G=c=1$. 

\section{Refined Parametrized-Kerr metric}
\label{sec:PK}
In this paper, we study a parameterized rotating BH spacetime with Kerr symmetries. Such a spacetime was originally proposed by Johannsen~\cite{Johannsen:2015pca}, which was further extended~\cite{Carson:2020dez} and refined~\cite{Yagi:2023eap} by one of the authors (see also~\cite{Papadopoulos:2018nvd,Baines:2023dhq} for related works). The general parameterized BH spacetime with Kerr symmetries contains several arbitrary functions of either the radial coordinate $r$ or the polar coordinate $\theta$, and it is of type I in the Petrov classification of spacetimes~\cite{Yagi:2023eap}. Here, we focus on probing a restricted class of this general spacetime such that its Petrov class remains of type D. The advantage of such type-D spacetime is that separable BH perturbation equations can be formulated~\cite{Guo:2023wtx}, similar to the original work by Teukolsky for Kerr~\cite{Teukolsky:1973ha}.

The line element for the restricted class of the refined parameterized BH spacetime with Kerr symmetries, hereafter referred to as the PK metric, is given by~\cite{Yagi:2023eap}\footnote{There is also a freedom to introduce an arbitrary function of $\theta$ while  preserving the Kerr symmetries as well as the Petrov class of type D as studied in~\cite{BenAchour:2025uzp}.}
\begin{align}
\label{eq:PK_metric}
    ds^2 =&   - \frac{A_5 - a^2 \sin ^2\theta }{\Sigma } dt^2 \nonumber \\
&  -\frac{2a \sin ^2\theta  \left(r^2+a^2-A_5\right)}{\Sigma } dt d\phi \nonumber \\
& + \frac{\left(r^2+a^2\right)^2  -a^2 A_5 \sin ^2\theta}{\Sigma }\sin ^2\theta d\phi^2 \nonumber \\
&  +  \Sigma \left( \frac{dr^2}{A_5}+d\theta^2\right)\,, 
\end{align}
where $\Sigma = r^2 + a^2 \cos^2\theta$ with $a$ representing the spin parameter while $A_5(r)$ is an arbitrary function of $r$. The above metric reduces to the Kerr one when
\begin{equation}
    A_5^\mathrm{(Kerr)} = r^2 - 2 M r + a^2\,,
\end{equation}
with the BH mass $M$. It is often convenient to expand $A_5$ at infinity as
\begin{align}
\label{eq:A5_expansion}
    A_5(r) & = r^2 \left[ 1 - \frac{2M}{r} + \frac{a^2}{r^2} +  \sum\limits_{n=1}^\infty\alpha_{5n}\left(\frac{M}{r}\right)^n \right]\,, 
\end{align}
where $\alpha_{5n}$ are constant parameters.
Example BH spacetimes that can be mapped to the line element in Eq.~\eqref{eq:PK_metric} include braneworld~\cite{Aliev:2005bi}, Hayward~\cite{Hayward:2005gi}, Bardeen~\cite{Bardeen_proceedings}, Ghosh~\cite{Ghosh:2014pba}, and Kalb-Ramond~\cite{Kumar:2020hgm} (see Appendix A of~\cite{Yagi:2023eap} for more details on the mapping), as well as the rotating BH in the modified gravity (MOG) or Kerr-MOG~\cite{Moffat:2014aja} and the Simpson--Visser regular rotating BH or ``eye of the storm''~\cite{Simpson:2021dyo} (see~\cite{BenAchour:2025uzp} for the mapping). In this paper, we use the form of $A_5$ in Eq.~\eqref{eq:A5_expansion}, and our goal is to constrain the deviation parameters $\alpha_{5n}$.
\section{Orbital motion}
\label{sec:orbital_motion}
In this section, we study the geodesic motion of a test particle in PK spacetime introduced in Sec.~\ref{sec:PK}. Since the spacetime is stationary and axisymmetric and admits a Carter-like constant, the geodesic equations remain separable as in the case of a Kerr metric background~\cite {Carter:1968rr,Johannsen:2013szh,Yagi:2023eap}. Here, we focus on equatorial circular orbits for studying adiabatic inspirals.

We begin by describing the conserved quantities associated with the geodesic motion. A test particle follows the geodesic equation $u^\nu \nabla_\nu u^\mu = 0$, where $u^\mu = dx^\mu/d\tau$ is the four-velocity and $\tau$ is the proper time. The two Killing vectors $(\partial/\partial t)^\mu$ and $(\partial/\partial \phi)^\mu$ give rise to the conserved energy and (the $z$ component of) angular momentum of the particle, $E = -p_t$ and $L_z = p_\phi$, where $p_\mu = \mu u_\mu$ is the four-momentum with particle's mass $\mu$. In addition, the PK spacetime admits a Carter-like constant $C$ that makes the Hamilton-Jacobi equation separable~\cite{Carter:1968rr}. The geodesic equations separate into first-order differential equations for each coordinate:
\allowdisplaybreaks
\begin{subequations}
\label{eq:geodesics}
\begin{align}
&\Sigma^2 \lb\mu\frac{dr}{d\tau}\rb^2
=\left[E(r^2+a^2)-aL_z\right]^2
\nonumber\\
&\quad-A_5\left[\mu^2 r^2+(L_z-aE)^2+C\right]
\equiv \m R(r)\,,
\label{eq:geodesic_r}
\\
&\Sigma^2 \lb\mu\frac{d\theta}{d\tau}\rb^2
=C-\cot^2\theta\,L_z^2
-a^2\cos^2\theta\,(\mu^2-E^2)\,,
\label{eq:geodesic_theta}
\\
&\Sigma \lb\mu\frac{d\phi}{d\tau}\rb
=\csc^2\theta\,L_z
+aE\lb\frac{r^2+a^2}{A_5}-1\rb
\nonumber\\
&\quad-\frac{a^2L_z}{A_5}\,,
\label{eq:geodesic_phi}
\\
&\Sigma \lb\mu\frac{dt}{d\tau}\rb
=E\left[\frac{(r^2+a^2)^2}{A_5}
-a^2\sin^2\theta\right]
\nonumber\\
&\quad+aL_z\lb 1-\frac{r^2+a^2}{A_5}\rb\,.
\label{eq:geodesic_t}
\end{align}
\end{subequations}
The above equations reduce to the familiar Kerr expressions~\cite{Carter:1968rr} upon setting $A_5=\Delta_K \equiv r^2 - 2Mr + a^2$. Notice that non-Kerr corrections enter the geodesic motion only through the single function $A_5(r)$.

We now consider the restricted case of an equatorial motion by setting $\theta = \pi/2$, and we set the Carter constant $C = 0$. The radial motion is then governed by Eq.~\eqref{eq:geodesic_r} with the radial potential
\be
\label{eq:radial_potential}
\m R(r)
=
\left[(r^2+a^2)E-aL_z\right]^2
-
A_5
\left[\mu^2 r^2+(L_z-aE)^2\right]\,.
\ee
Circular orbits at radius $r=r_0$ satisfy
\be
\label{eq:circular_conditions}
\m R(r_0)=0\,,
\qquad
\frac{d\m R}{dr}\bigg|_{r=r_0}=0\,,
\ee
which determine the energy and angular momentum as functions of the orbital radius. For convenience, let us define
\be
\label{eq:B_def}
\m B(r) \equiv a^2 - A_5(r) + \frac{r}{2} A_5'(r)\,,
\ee
where the prime denotes a derivative with respect to $r$. For Kerr metric, we simply have $\m B(r) =M r$.
Solving Eq.~\eqref{eq:circular_conditions} then yields
\begin{align}
&E = \mu\,\frac{A_5 - a^2 \pm a \sqrt{\m B}}{r\,\sqrt{A_5 - a^2 - \m B \pm 2 a \sqrt{\m B}}}\,,
\label{eq:E_circ}
\\
&L_z = \pm\mu\,\frac{ (r^2+a^2)\sqrt{\m B} \mp a\, (r^2 + a^2 - A_5)}{r\,\sqrt{A_5 - a^2 - \m B \pm 2 a \sqrt{\m B}}}\,,
\label{eq:Lz_circ}
\end{align}
where the upper (lower) signs correspond to prograde (retrograde) orbits. Next, the orbital angular frequency can be computed as $\Omega= d\phi/dt\equiv (d\phi/d\tau)/(dt/d\tau)$, which takes the following compact form
\be
\label{eq:Omega_circ}
\Omega = \pm \frac{\sqrt{\m B}}{r^2 \pm a \sqrt{\m B}}\,.
\ee
In the Kerr limit, Eqs.~\eqref{eq:E_circ}--\eqref{eq:Omega_circ} reduce to the well-known expressions for equatorial circular geodesics~\cite{Bardeen:1972fi}, with e.g.~$\Omega = \pm M^{1/2}/(r^{3/2} \pm a M^{1/2})$. %

Finally, we need to determine the location of the innermost stable circular orbit (ISCO), which marks the end of the adiabatic inspiral regime. A circular orbit is stable against radial perturbations when $d^2\m R/dr^2 < 0$, and the ISCO is therefore determined by the stability condition
\be
\label{eq:ISCO_condition}
\frac{d^2\m R}{dr^2}\bigg|_{r=r_{\rm ISCO}} = 0\,,
\ee
supplemented by Eq.~\eqref{eq:circular_conditions}. Note that for a general $A_5(r)$, Eq.~\eqref{eq:ISCO_condition} needs to be solved numerically to determine the ISCO location.
\section{Modified Teukolsky formalism for Refined Parametrized-Kerr metric}\label{sec:teuk_formalism}
In this section, we solve the \emph{modified} Teukolsky equation for a background spacetime described by the PK metric in Eq.~\eqref{eq:PK_metric}. Using the separation of variables technique, we will split the modified Teukolsky equation into an angular and a radial equation. We will implement the SN transformation to compute the radial variable that solves the homogeneous radial equation. We will then construct solutions to the inhomogeneous radial equation using Green's function method.

We first require a Teukolsky-like equation governing the outgoing GW perturbations on a PK metric background, which we present in Appendix~\ref{app:mod_teuk} following Ref.~\cite{Guo:2023wtx}. The key equation is the following\footnote{Kumar \emph{et al}.~\cite{Kumar:2025jsi} used a different gauge choice when studying GWs from EMRIs in braneworld using the modified-Teukolsky formulation.}:
\begin{align}\label{eq:mod_teuk}
& \Big[(\Delta+3 \gamma-\bar{\gamma}+4 \mu+\bar{\mu})(D+4 \epsilon-\rho)\nonumber\\
&- (\bar{\delta}+3 \alpha+\bar{\beta}-\bar{\tau}+4 \pi)(\delta+4 \beta-\tau)\nonumber\\
&- 3 \Psi_2 - 6 \Lambda \Big]^{(0)} \Psi_4^{(1)}\nonumber\\
& = T_4\,,
\end{align}
where over bars represent complex conjugate, $D=l^\mu\partial_\mu$, $\Delta=n^\mu\partial_\mu$, $\delta=m^\mu\partial_\mu$, and $\bar\delta=\bar m^\mu\partial_\mu$ are the directional derivatives along the null tetrad vectors $\bm{l}$, $\bm{n}$, $\bm{m}$, and $\bm{\overline{m}}$, respectively. $(\gamma,\mu,\epsilon,\rho,\alpha,\beta,\tau)$ are spin coefficients, $\Lambda$ is a Newman-Penrose (NP) Ricci scalar, $\Psi_i$ are Weyl scalars, while we defined the source term $T_4$ in terms of perturbed Ricci scalars in Eq.~\eqref{eq:T4_Def}. To solve the above equation, we first choose a suitable set of tetrads $(\bm{l},\,\bm{m},\,\bm{\overline{m}},\,\bm{n})$ in terms of the metric functions of the PK metric, with
\ba
&&l^{\mu}=\left[\frac{r^2+a^2}{A_5}, 1,0, \frac{a}{A_5}\right]\,,\\
&&n^{\mu} =\frac{1}{2 \Sigma}\left[r^2+a^2,-A_5, 0, a\right]\,, \\
&&m^{\mu} =\frac{1}{2^{1 / 2}(r+i a \cos \theta)}\left[i a \sin \theta, 0,1, \frac{i}{\sin \theta} \right],\nonumber \\
\ea
and $\overline{m}^{\mu}$ is the complex conjugate of $m^{\mu}$.
Using the above set of tetrads in Eq.~\eqref{eq:mod_teuk} and introducing two new variables via $T_4=\rho^4 T_{(-2)}$ and $\Psi_{4}^{(1)}=\rho^4\Psi_{(-2)}$~\footnote{We use the subscript $(-2)$ here since we are focusing on outgoing GWs, which correspond to spin $s=-2$.}, with $\rho=-1/(r-ia\cos\theta)$ being the background spin coefficient, the modified Teukolsky equation becomes 
\bw
\ba\label{eq:mod_teuk_coord}
&&\left[\frac{(\mathit{a}^2 + r^2)^2}{A_5} -  \mathit{a}^2 \sin^2\theta \right] \partial_t^2\Psi_{(-2)} + \partial_t\Psi_{(-2)} \left[-4i \mathit{a} \cos\theta - 8 r+ \frac{2 (\mathit{a}^2 + r^2)A_5'}{A_5}\right] \nonumber\\
&&-  A_5^2 \left(- \frac{A_5'\partial_r\Psi_{(-2)}}{A_5^2}
+ \frac{\partial_r^2\Psi_{(-2)}}{A_5}\right)  -  \csc\theta \left(\cos\theta \partial_{\theta}\Psi_{(-2)} + \sin\theta \partial_{\theta}^2\Psi_{(-2)}\right) + \left(4i \cot\theta \csc\theta + \frac{2 \mathit{a} A_5'}{A_5}\right) \partial_{\phi}\Psi_{(-2)} \nonumber\\
&&+ \left[-2 \mathit{a} + \frac{2 \mathit{a} (\mathit{a}^2 + r^2)}{A_5}\right] \partial_{\phi}\partial_t\Psi_{(-2)} + \left(\frac{\mathit{a}^2}{A_5} -  \csc^2\theta\right)   \partial_{\phi}^2\Psi_{(-2)}+(2 + 4 \cot^2\theta) \Psi_{(-2)}=2\Sigma T_{(-2)}\,.
\ea
\ew

\subsection{Solving source-free radial Teukolsky equation}
For the separation of variables, let us first consider the homogeneous case where the source term $T_{(-2)}=0$. Due to the axisymmetry of the PK metric, we can express $\Psi_{(-2)}$ as a product of functions of radial and angular coordinates in a similar manner as that of Kerr: 
\begin{equation}
    \Psi_{(-2)}= R(r) S(\theta) e^{-i \omega t}e^{i m \phi}\,,
\end{equation}
with $m$ as an integer. The separation of variables then allows us to obtain ordinary differential equations for both the radial variable $R(r)$ and the angular variable $S(\theta)$. Using $\Psi_{(-2)}$ to the source-free case of Eq~\eqref{eq:mod_teuk_coord}, we can separate the radial and angular equations as~\cite{Guo:2023wtx}
 \ba\label{eq:Mod_Rad}
(A_5)^{2}\frac{d}{dr}\lb A_5^{-1}\frac{dR}{dr} \rb-V(r)R=0\,,
\ea
with
\be
V(r)=\lambda+8 i r \omega -\frac{K^2 + 2i K A_5'}{A_5}\,,
\ee
and 
\ba
&&\frac{1}{\sin \theta} \frac{d}{d \theta}\left(\sin \theta \frac{d S}{d \theta}\right)+\nonumber\\
&&\left(a^2 \omega^2 \cos ^2 \theta-\frac{m^2}{\sin ^2 \theta}+4 a \omega  \cos \theta+\frac{4 m \cos \theta}{\sin ^2 \theta}\right.\nonumber\\
&&\quad\quad\left.-4 \cot ^2 \theta-2+A\right) S=0\,.
\ea
Here $K=- a m + (r^2 + a^2) \omega $, the separation constants $\lambda$ and $A$ are related as $\lambda=A+a^2\omega^2-2am\omega$ while prime ($'$) denotes a derivative with respect to $r$. Notice that the above angular equation  is the same as that for a Kerr metric background in GR. In particular, the angular equation forms an eigenvalue problem of spin-weighted spheroidal harmonics with spin $s=-2$~\cite{Teukolsky:1973ha}. On the other hand, the radial equation contains the PK variable $A_5$ and its radial derivative. This radial equation, in general, will be different from that of the Kerr case, while it is identical to the radial equation for Kerr-Newman BH perturbation within the Dudley-Finley approximation in~\cite{Berti:2005eb} once one generalizes $\Delta (\equiv r^2 - 2 M r + a^2 + Q^2)$ to $A_5$. Since solutions to the angular equation are already known to us, in the next subsection, we will focus on solving the \emph{modified} radial Teukolsky equation in Eq.~\eqref{eq:Mod_Rad}.

\subsubsection{Asymptotic solutions to the homogeneous radial equation}\label{subsec:hom_radial}
 To solve the modified radial Teukolsky equation in Eq.~\eqref{eq:Mod_Rad} numerically, we first need to find the boundary conditions. More specifically, we need the behavior of $R(r)$ at spatial infinity and near the horizon, which correspond to the asymptotic solutions to the modified radial Teukolsky equation. We derive these asymptotic solutions in Appendix~\ref{app:asymptotics_R} and summarize the results here. Near infinity, the radial solutions behave as
\be\label{eq:R_inf}
R \sim \frac{e^{-i\omega r_*}}{r}\,, \quad \text{or}\quad R\sim r^3e^{i\omega r_*}\,,
\ee
where $r_*$ is the tortoise coordinate defined as
\be\label{eq:tortoise_def}
\frac{dr_*}{dr}=\frac{r^2+a^2}{A_5}\,.
\ee
Above solutions are the same as those for a Kerr BH, since the non-Kerr corrections appear at a subleading order in $1/r$. Similar to the Kerr case, the horizons of the PK BH are located at the roots of $A_5=0$, and we denote the outermost horizon, i.e., the largest root, by $r_1$. Near $r_1$, the radial solutions behave as (see App.~\ref{app:asymptotics_R} for details)
\be\label{eq:R_Hor}
R\sim (A_5)^2 e^{-i p r_*}\quad \text{or} \quad e^{i p r_*}\,,
\ee
where
\be\label{eq:pDef}
p=\omega-m\omega_{\mathrm{H}}=\omega-\frac{m a}{r_1^2+a^2}\,.
\ee
Here we defined $\omega_{\mathrm{H}}=a/(r_1^2+a^2)$, which is the angular velocity at which an inertial observer is seen to rotate at the horizon due to frame-dragging~\cite{Sasaki:2003xr,Hughes:1999bq}, and $p$ can be thought of as an effective wave frequency near the horizon~\cite{Hughes:2000pf,Lo:2023fvv}.

The homogeneous second-order ODE in the modified radial Teukolsky equation for $R(r)$ in Eq.~\eqref{eq:Mod_Rad} admits two linearly independent solutions. We can construct two such solutions $R^{\mathrm{in}}$ and $R^{\mathrm{up}}$ satisfying the conditions of a purely ingoing wave near the outer horizon and a purely outgoing wave near radial infinity, respectively. Using the near-horizon behavior in Eq.~\eqref{eq:R_Hor} and near-infinity behavior in Eq.~\eqref{eq:R_inf}, we construct such solutions in the following manner:
\begin{equation}
    \label{eq:RHomIn}
    R^{\mathrm{in}}= 
    \begin{cases}
        B^{\text {trans }} (A_5)^{2}e^{-i p r_*}, & (r_* \rightarrow -\infty)\,, \\
        B^{\mathrm{inc}} \frac{e^{-i \omega r_*}}{r}+B^{\mathrm{ref}} r^3 e^{i \omega r_*}\,, & (r_* \rightarrow \infty)\,,
    \end{cases}
\end{equation}
and
\begin{equation}
    \label{eq:RHomUp}
    R^{\mathrm{up}}= 
    \begin{cases}
        C^{\mathrm{ref}} (A_5)^{2}e^{-i p r_*}+C^{\mathrm{inc}} e^{i p r_*}\,, & (r_*\rightarrow -\infty) \\
        C^{\text {trans }} r^3 e^{i \omega r_*}\,, & (r_*\rightarrow \infty)\,.
    \end{cases}
\end{equation}
Here we followed Ref.~\cite{Lo:2023fvv} for naming the constant coefficients $B$ and $C$ in the amplitude of each solution~\footnote{Physically, the amplitude coefficients have the following meaning: one can picture a left-going wave sent from radial infinity towards the horizon (or right-going wave from horizon to infinity) with solutions $R^{\mrm{in}}$ ($R^{\mrm{up}}$), with incident amplitudes $B^{\mrm {inc}}$ ($C^{\mrm {inc}}$). Part of the wave that transmits through the ``potential barrier'' travels with amplitude $B^{\mathrm{trans}}$ ($C^{\mathrm{trans}}$), and the part that is reflected travels with amplitude $B^{\mathrm{ref}}$ ($C^{\mathrm{ref}}$)~\cite{Lo:2023fvv,Pound:2021qin}.}.

In the later sections, we will see that the coefficients in the amplitudes in Eqs.~\eqref{eq:RHomIn}--\eqref{eq:RHomUp} are required to compute the energy fluxes of the radiation. In principle, one can numerically solve the modified radial equation in Eq.~\eqref{eq:TeukRadY} to solve for the coefficients. For example, for the solution that is purely ingoing at the horizon ($R^{\mrm {in}}$), one can start with a transmitted wave with setting $B^{\mrm{trans}}$ to unity in Eq.~\eqref{eq:RHomIn}, and then integrate Eq.\eqref{eq:TeukRadY} outward to extract the coefficients $B^{\mrm{inc}}$ and $B^\mrm{ref}$ at a large distance. Such an approach, however, has one major problem: there is a relative factor of $r^4$ when comparing the term $e^{i \omega r_*}$ with the one for $e^{-i \omega r_*}$. This implies that, while numerically solving Eq.~\eqref{eq:TeukRadY}, the part that is outgoing at infinity dominates the ingoing part, making it difficult to extract the coefficients $B^{\mrm{inc}}$ and $B^\mrm{ref}$ with high precision. This difficulty traces back to the fact that the potential $\tilde V(r)$ in Eq.~\eqref{eq:TeukRadY} is a long-range potential. Namely, when expanded in $1/r$, $\tilde V$ scales as $\omega^2+\m O (1/r)$. This problem also appears when a perturbation around a Kerr BH is considered, and to resolve the issue, Sasaki and Nakamura proposed a transformation to convert the long-range potential to a short-range one for spin $s=-2$~\cite{Nakamura:1981kk,Sasaki:1981sx}, which was later generalized for arbitrary spins in Ref.~\cite{Hughes:2000pf}. We will next perform the SN transformation for the PK metric to achieve a short-range potential in order to numerically compute the coefficients necessary for energy fluxes.
\subsubsection{Sasaki--Nakamura transformation}
The original SN transformation removes the long-range potential terms in the homogeneous radial Teukolsky equation for a Kerr metric and produces a new equation with a short-range potential structure. Such an equation ensures that the solutions can be expressed as simple plane waves near the horizon and near infinity.  The PK metric in Eq.~\eqref{eq:PK_metric} is very similar to the Kerr metric in its structure, with only replacing $\Delta_K$ in the Kerr metric with a more general function of the radial coordinate: $A_5$. For such a metric, we find the SN transformation to be very similar to the one for the Kerr metric derived in Refs.~\cite{Hughes:2000pf,Sasaki:1981sx}. 

First, let us write the source-free modified radial Teukolsky equation in Eq.~\eqref{eq:Mod_Rad} as
\be
\frac{d^2R}{dr_*^2}+F(r)\frac{dR}{dr_*}+(\omega^2-U(r))R=0\,.
\ee
The problem with a long-range potential is encoded in the functions $F$ and $U$. Namely, as $r\rightarrow\infty$, both $F(r)$ and $U(r)$ have $1/r$ terms to leading order. On the other hand, as $r\rightarrow r_1$, both functions scale as $\m O ((r-r_1)^{0})$. We aim to transform the variable $R(r)$ to some new variable $X(r)$ such that the new variable satisfies a similar equation:
\be\label{eq:GSN}
\frac{d^2X}{dr_*^2}-\m F(r)\frac{dX}{dr_*}-\m U(r)X=0\,.
\ee
Requirements for the functions $\m F$ and $\m U$ being short-ranged are the following: As $r\rightarrow\infty$, $\m F \sim 1/r^2$ and $\m U \sim -\omega^2+\m O(1/r^2)$, and as $r\rightarrow r_1$, $\m F \sim \m O (r-r_1)$ and $\m U \sim -p^2+\m O (r-r_1)$~\footnote{Alternatively, $\m F=\m O({r_*}^{-n})$ and $\m U=(i K/(r^2+a^2))^2+O({r_*}^{-n})$ with $n\geq 2$ as $r_*\rightarrow \pm \infty$~\cite{Sasaki:1981sx}.}.

The transformation from variable $R(r)$ to $X(r)$ is performed in two steps. In the first step, we transform $R(r)$ to an intermediate variable $\chi(r)$ using a generalized Darboux transformation~\cite{Glampedakis:2017rar}. Using such a transformation, one transforms $R(r)$ and $R'(r)$ into a new pair of functions ($\chi(r),\,\chi'(r)$) using two weighting functions $\alpha (r)$ and $\beta (r)$\footnote{The weighting functions $\alpha(r)$ and $\beta(r)$ here are different from the NP spin coefficients $\alpha$ and $\beta$ in Eq.~\eqref{eq:mod_teuk}.} as
\ba\label{eq:ChisToRs}
\begin{bmatrix}
\chi\\
\chi'\\
\end{bmatrix}
=
\begin{bmatrix}
&\alpha & \beta A_5^{-1}\\
&\alpha'+\beta V A_5^{-2} & \alpha+\beta' A_5^{-1}\\
\end{bmatrix}
\begin{bmatrix}
R\\
R'\\
\end{bmatrix}\,.
\ea
We utilized Eq.~\eqref{eq:Mod_Rad} to replace $R''(r)$ in terms of $R'(r)$ and $R(r)$ in the above equation. Inversion of the above relationship gives us ($\chi(r),\,\chi'(r)$) in terms of ($R(r),\,R'(r)$) as
\ba\label{eq:RtoChis}
\begin{bmatrix}
R\\
R'\\
\end{bmatrix}
=\frac{1}{\eta}
\begin{bmatrix}
&\alpha+\beta' A_5^{-1} &-\beta A_5^{-1}\\
&-(\alpha'+\beta V A_5^{-2}) & \alpha\\
\end{bmatrix}
\begin{bmatrix}
\chi\\
\chi'\\
\end{bmatrix}\,.
\ea
Here $\eta$ is the determinant of the transformation matrix in Eq.~\eqref{eq:ChisToRs} which is
\be\label{eq:eta}
\eta=\alpha (\alpha+\beta'A_5^{-1})-\beta A_5^{-1}(\alpha'+\beta V A_5^{-2})\,.
\ee
Substituting Eq.~\eqref{eq:RtoChis} into Eq.~\eqref{eq:Mod_Rad} and simplifying, we can express the radial Teukolsky equation in terms of $\chi (r)$:
\be\label{eq:Teuk_Hom_chi}
A_5^{2}(A_5^{-1} \chi')'-A_5 F_1(r)\chi'-U_1(r)\chi=0\,.
\ee
The potentials $F_1$ and $U_1$ have a very similar form as those in Ref.~\cite{Hughes:2000pf} with spin $s=-2$, with
\ba
&&F_1=\frac{\eta'}{\eta}\,,\\
&&U_1=V+\frac{1}{\beta A_5^{-2}}\left[(2\alpha+\beta'A_5^{-1})'-F_1(\alpha+\beta'A_5^{-1})\right]\,.\nonumber \\
\ea

In the next step, we further transform the variable $\chi$ to $X$ as
\be\label{eq:chiToX}
X=\left[A_5^{-2}(r^2+a^2)\right]^{1/2}\chi\,,
\ee
which is motivated by a similar transformation for the Kerr BH case. Substituting $\chi(r)$ in terms of $X(r)$ to Eq.~\eqref{eq:Teuk_Hom_chi} and changing the derivative from $r$ to $r_*$ using Eq.~\eqref{eq:tortoise_def}, we achieve the SN equation in Eq.~\eqref{eq:GSN}. The SN potentials are then the following:
\ba\label{eq:SN_Potential_F}
&&\m F=\frac{A_5 F_1}{(r^2+a^2)}\,,\\
&&\m U=\frac{A_5 U_1}{(r^2+a^2)^2}+G^2+\frac{A_5 G'}{(r^2+a^2)}-\frac{A_5 G F_1}{(r^2+a^2)}\,,\nonumber \\
\label{eq:SN_Potential_U}
\ea
where $G$ is defined in Eq.~\eqref{eq:G}.

So far, we have not chosen the weighting functions $\alpha(r)$ and $\beta (r)$ that relate $\chi(r)$ to $R(r)$. To determine the relationship between $R(r)$ and $\chi(r)$, we first define two operators
\be
J_{\pm}=\frac{d}{dr}\pm\frac{iK}{A_5}\,.
\ee
A suitable choice that reproduces the relationship between $R(r)$ and $\chi(r)$ for $s=-2$ in the Kerr limit in Refs.~\cite{Hughes:2000pf,Sasaki:2003xr} is the following:
\be\label{eq:alpha_beta}
\chi=(r^2+a^2)A_5 \,g_0(r)J_-\left[g_1(r)J_-\lb\frac{g_2(r)R}{r^2+a^2}\rb\right]\,,
\ee
where $g_0=r^2/(r^2+a^2),\,g_1=1$, and $g_2=(r^2+a^2)/r^2$. We can convert $R''(r)$ in the above equation in terms of $R(r)$ and $R'(r)$ using Eq.~\eqref{eq:Mod_Rad} and compare the resultant expression with $\chi(r)$ in Eq.~\eqref{eq:ChisToRs} to extract $\alpha$ and $\beta$. Afterwards, we can compute $\m F$ and $\m U$ using Eqs.~\eqref{eq:SN_Potential_F} and~\eqref{eq:SN_Potential_U} respectively. Expanding the resultant SN potentials near infinity and the horizon, it is straightforward to check that the potentials are indeed short-ranged.
\subsubsection{Solutions to SN equations}
Similar to the homogeneous radial Teukolsky equation, the SN equation allows two linearly independent solutions, and we can choose them as purely ingoing and purely outgoing at the outermost horizon and at radial infinity, respectively. The short-range property of SN potentials in Eqs.~\eqref{eq:SN_Potential_F}--~\eqref{eq:SN_Potential_U} implies that the SN equation in Eq.~\eqref{eq:GSN} becomes $d^2X/d{r_*}^2+\omega^2 X=0$ and $d^2X/d{r_*}^2+p^2 X=0$ as $r\rightarrow\infty$ and $r\rightarrow r_1$, respectively. The solutions are then constructed from superpositions of plane waves:
\begin{equation}
    \label{eq:Xin}
X^{\mathrm{in}}=
\begin{cases}
    B_{\mathrm{SN}}^{\text {trans }} e^{-i p r_*}, & (r_* \rightarrow -\infty)\,, \\
    B_{\mathrm{SN}}^{\mathrm{inc}} e^{-i \omega r_*}+B_{\mathrm{SN}}^{\mathrm{ref}} e^{i \omega r_*}, & (r_* \rightarrow \infty)\,,
\end{cases}
\end{equation}
\begin{equation}
    \label{eq:Xup}
    X^{\mathrm{up}}= 
    \begin{cases}
        C_{\mathrm{SN}}^{\mathrm{ref}} e^{-i p r_*}+C_{\mathrm{SN}}^{\mathrm{inc}} e^{i p r_*}\,, & (r_*\rightarrow -\infty)\,, \\
        C_{\mathrm{SN}}^{\text {trans }} e^{i \omega r_*}, &(r_*\rightarrow \infty)\,.
    \end{cases}
\end{equation}
The coefficients in the amplitudes have similar physical interpretations as those in Eqs.~\eqref{eq:RHomIn}--\eqref{eq:RHomUp}. Unlike the solutions $R$ to the radial Teukolsky equations, any $r$-dependent relative factors are absent in the above solutions. As such, solving the SN equation numerically with the above solutions as boundary conditions does not pose similar challenges. In our numerical calculations, we also include higher-order corrections to these asymptotic solutions, which we present in Appendix~\ref{app:higher-order-asymptotics}.

It is possible to relate the reflection, transmission, and incidence coefficients in asymptotic solutions $X$ in Eqs.~\eqref{eq:Xin}--\eqref{eq:Xup} to those for $R$ in Eqs.~\eqref{eq:RHomIn}--\eqref{eq:RHomUp}. Such relations are necessary to reconstruct the Teukolsky radial function $R(r)$ from the SN function $X(r)$. To do so, first, from Eq.~\eqref{eq:alpha_beta} and Eq.~\eqref{eq:chiToX}, we can construct an operator $\Lambda_{\mathrm{SN}}$ such that $X(r)=\Lambda_{\mathrm{SN}} \, R(r)$, with
\be
\Lambda_{\mathrm{SN}} \, R=(r^2+a^2)^{1/2}A_5^{-1}\lb\alpha+\beta A_5^{-1}\frac{d}{dr}\rb R\,.
\ee
Similarly, we define an inverse operator that performs $R(r)=\Lambda_{\mathrm{SN}}^{-1} X(r)$, with
\ba
\Lambda_{\mathrm{SN}}^{-1}X&=&
\frac{1}{\eta}\bigg\{\Big[\left(\alpha+\beta^{\prime} A_5^{-1}\right)-\beta A_5^{-1} \frac{d}{d r}\Big]\nonumber\\
&&\times\frac{A_5 X}{\sqrt{r^2+a^2}}\bigg\}\,.
\ea
The operator $\Lambda_{\mathrm{SN}}$ (and $\Lambda_{\mathrm{SN}}^{-1}$) has the property that, for any function of the form $f(r)e^{\pm i k r}$, $\Lambda_{\mathrm{SN}} \left[f(r)e^{\pm i k r}\right]\propto e^{\pm i k r}$. As a result, applying $\Lambda_{\mathrm{SN}}$ to $R(r)$ in Eqs.~\eqref{eq:RHomIn}--\eqref{eq:RHomUp}, and taking the limit of the amplitudes to an appropriate boundary such as $r\rightarrow\infty$ (or $r\rightarrow r_1$, depending on which coefficient one wishes to extract) and comparing with $X(r)$ in Eqs.~\eqref{eq:Xin}--\eqref{eq:Xup}, we can relate the SN and Teukolsky coefficients. Alternatively, we can apply $\Lambda_{\mathrm{SN}}^{-1}$ on $X(r)$ and compare with the asymptotic solutions of $R(r)$. For some coefficients, the latter is more advantageous than the former. We summarize the final results relating the two sets of coefficients as follows:
\ba
&&\frac{B_{\mathrm{SN}}^{\text {trans }}}{B^{\text {trans }}}=\frac{C_{\mathrm{SN}}^{\text {ref }}}{C^{\text {ref}}}=\mathfrak{d}_{lm\omega}\,,\label{eq:coef_Btrans}\\
&&\frac{B_{\mathrm{SN}}^{\text {ref}}}{B^{\text {ref}}}=\frac{C_{\mathrm{SN}}^{\text {trans}}}{C^{\text {trans}}}=-\frac{\mathfrak c_0}{4\omega^2}\,,\label{eq:coef_Bref}\\
&&\frac{B_{\mathrm{SN}}^{\text {inc}}}{B^{\text{inc}}}=-4\omega^2\,,\label{eq:coef_Binc}\\
&&\frac{C_{\mathrm{SN}}^{\text {inc}}}{C^{\text{inc}}}=\frac{1}{\mathfrak e_{lm\omega}}\,,\label{eq:coef_Cinc}
\ea
where
\ba
&&\mathfrak c_0=\lambda^2+2\lambda-12a\omega(a\omega-m)-6i\omega\sum_{i=1}^n r_i\,,\label{eq:frak_c0}\\
&&\mathfrak d_{lm\omega}=-2\sqrt{r_1^2+a^2}\,\Big[2p(r_1^2+a^2)+iA_5'(r_1)\Big]\nonumber\\
&&\qquad\qquad\times\Big[p(r_1^2+a^2)+iA_5'(r_1)\Big]\,,\\
&&\mathfrak e_{lm\omega}=\frac{p\,\mathfrak d_{lm\omega}}{\eta(r_1)\left[p(r_1^2+a^2)+iA_5'(r_1)\right]}\,,
\ea
with $\eta$ given in Eq.~\eqref{eq:eta}. In the Kerr limit, $A_5\rightarrow\Delta_K$, $r_1\rightarrow r_+$, and $\sum_{i}r_i\rightarrow 2M$, for which Eqs.~\eqref{eq:coef_Btrans}--\eqref{eq:coef_Binc} reduce to Eqs.~(66)--(68) of Ref.~\cite{Sasaki:2003xr}, and Eq.~\eqref{eq:coef_Cinc} reduces to Eq.~(G25c) of Ref.~\cite{Lo:2023fvv}.
\subsection{Solutions to Teukolsky equations with a source}
\label{sec:teuk_source}
We now turn to the inhomogeneous case in which the GW perturbation is sourced by a secondary object orbiting the PK BH. In the presence of a source, we expand both the variable $\Psi_{(-2)}$ and the source term $T_{(-2)}$ in terms of the spin-weighted spheroidal harmonics $\slmw{S}(\theta)$ and Fourier modes,
\begin{align}
\Psi_{(-2)} &= \int_{-\infty}^{\infty} d\omega\sum_{lm} \slmw{R}(r)\,\slmw{S}(\theta)\, e^{i(m\phi-\omega t)}\,,\label{eq:psi_fourier}\\
-2\Sigma T_{(-2)} &= \int_{-\infty}^{\infty} d\omega\sum_{lm} \slmw{T}(r)\,\slmw{S}(\theta)\, e^{i(m\phi-\omega t)}\,.\nonumber
\end{align}
The radial function $\slmw{R}$ then satisfies the inhomogeneous version of the modified radial Teukolsky equation~\eqref{eq:Mod_Rad},
\be\label{eq:Teuk_InHom}
A_5^{2}\frac{d}{dr}\lb A_5^{-1}\frac{d}{dr}\slmw{R} \rb-V(r)\slmw{R}=\slmw{ T}\,,
\ee
where the source term $\slmw{T}$ for a circular binary is constructed explicitly in Appendix~\ref{app:source}. 

Due to the lack of field equations for the PK metric, we used the perturbed Einstein equations (as in GR) to relate the perturbed Ricci tensor components to the matter stress-energy tensor components. Such a treatment ignores any corrections to the perturbed field equations. As explained in Sec.~\ref{sec:intro}, similar approximations have been adopted and, in some cases, justified in previous studies of Kerr-Newman BHs~\cite{Berti:2005eb,Saha:2025nsg}, braneworld BHs~\cite{Rahman:2022fay,Zi:2024dpi,Kumar:2025njz,Kumar:2025jsi}, and parameterized BHs~\cite{Wu:2025obg}.

The inhomogeneous solution is obtained by the Green's-function method, using the two homogeneous solutions $\slmw{R}^{\rm in}$ and $\slmw{R}^{\rm up}$ constructed in Eqs.~\eqref{eq:RHomIn}--\eqref{eq:RHomUp}, which are respectively purely ingoing at the outer horizon and purely outgoing at infinity. A general solution that satisfies both boundary conditions is
\ba\label{eq:RInHom}
\slmw{R}(r)&=&\slmw{R}^{\rm in}(r)\!\int_r^{\infty}\!\frac{\slmw{R}^{\rm up}\,\slmw{T}}{A_5\, W}dr'
\nonumber\\
&&+\slmw{R}^{\rm up}(r)\!\int_{r_1}^r\!\frac{\slmw{R}^{\rm in}\,\slmw{T}}{A_5\, W}dr'\,,\nonumber\\
\ea
where the Wronskian is
\be
W=\slmw{R}^{\rm in}\,\frac{d}{dr}\slmw{R}^{\rm up}-\slmw{R}^{\rm up}\,\frac{d}{dr}\slmw{R}^{\rm in}\,.
\ee
Although $W$ is not itself constant, the \emph{scaled} Wronskian
\be\label{eq:ScaledWronskian}
\m W\equiv W\,\exp\!\left[-\!\int^r\!\frac{A_5'(r')}{A_5(r')}dr'\right]=W A_5^{-1}
\ee
is constant, which can be verified by taking a derivative of the above equation and using Eq.~\eqref{eq:Mod_Rad}. In the second equality above, we used $\int^r (A_5'/A_5)dr'=\ln A_5$. The scaled Wronskian retains the same form as in the Kerr case. Using $\m W$, Eq.~\eqref{eq:RInHom} can be written as
\ba\label{eq:InHomSol}
\slmw{R}(r)&=&\frac{1}{\m W}\bigg[\slmw{R}^{\rm in}\!\int_r^{\infty}\!\slmw{R}^{\rm up}\,\slmw{T}\,A_5^{-2}dr'
\bigg.\nonumber\\
&&\bigg.+\slmw{R}^{\rm up}\!\int_{r_1}^r\!\slmw{R}^{\rm in}\,\slmw{T}\,A_5^{-2}dr'\bigg]\,.\nonumber\\
\ea

Since $\m W$ is constant, it may be evaluated at either boundary. Using the asymptotic forms in Eqs.~\eqref{eq:RHomIn}--\eqref{eq:RHomUp}, we find, by taking the limit $r\rightarrow\infty$,
\be\label{eq:Wronskian_value}
\m W=2i\omega\, B^{\rm inc}C^{\rm trans}\,.
\ee
Alternatively, as  $r\rightarrow r_1$,
\ba
&\m W=B^{\mathrm{trans}}C^{\mathrm{inc}}\left[2ip(a^2+r_1^2)-2A_5'(r_1)\right]\,\nonumber\\
&=B^{\mathrm{trans}}C^{\mathrm{inc}}\left[2ip(a^2+r_1^2)-\frac{2}{r_1^{n-2}}\m P_1\right]\,\label{eq:eq:Wronskian_value2}
\ea
where in the second line of the above equation we used Eq.~\eqref{eq:A_5prime_ri}. Comparing Eq.~\eqref{eq:Wronskian_value} with Eq.~\eqref{eq:eq:Wronskian_value2} gives the following identity, which can be used as a sanity check for the accuracy of numerical solutions:
\be
\frac{B^{\mathrm{inc}}}{B^{\mathrm{trans}}}=\frac{C^{\mathrm{inc}}}{C^{\mathrm{trans}}}\left[\frac{p(a^2+r_1^2)}{\omega}+\frac{2i\m P_1}{2\omega r_1^{n-2}}\right]\,.
\ee
\section{Energy fluxes}\label{sec:fluxes}
Once we have solutions to the Teukolsky equations in hand, we next proceed to construct GW fluxes. Such fluxes we compute are radiated towards infinity ($\dot E_{\infty}$) and into the horizon ($\dot E _{H}$).  First, let us rewrite the solution to the radial modified Teukolsky equation in Eq.~\eqref{eq:InHomSol} as
\be
\slmw{R}=\slmw{R}^{in}\slmw{\tilde Z}^{\infty}+\slmw{R}^{up}\slmw{\tilde Z}^{H}\,,
\ee
where we have defined the following quantities 
\begin{subequations}
\ba
&&\slmw{\tilde Z}^{H}=\frac{1}{\m W}\int_{r_1}^r\slmw{R}^{in}\,\slmw{T}\,A_5^{-2}dr'\,.\\
&&\slmw{\tilde Z}^{\infty}=\frac{1}{\m W}\int_r^{\infty}\slmw{R}^{up}\,\slmw{T}\,A_5^{-2}dr'\,.
\ea
\end{subequations}
Then, towards radial infinity and horizon, the solution $\slmw{R}$ takes the following form,
\begin{subequations}
\ba
&&\slmw{R}(r\rightarrow \infty)=\slmw{\tilde Z}^{H}C^{\mathrm{trans}}\,r^{3}e^{i\omega r_*}\,,\\
&&\slmw{R}(r\rightarrow r_1)=\slmw{\tilde Z}^{\infty}  B^{\mathrm{trans}}\,A_5^{2}e^{-ipr_*}\,.
\ea
\end{subequations}

It is convenient to absorb the transmission coefficients into the definition of amplitude modes and express the radial solution at infinity (horizon) in terms of a new quantity $
\slmw{Z}^{H}$ ($\slmw{Z}^{\infty}$) as
\begin{subequations}\label{eq:R_infinity_amplitude}
\ba
&&\slmw{R}(r\rightarrow \infty)=\slmw{Z}^{H}\,r^{3}e^{i\omega r_*}\,,\\
&&\slmw{R}(r\rightarrow r_1)=\slmw{Z}^{\infty}A_5^{2}\,e^{-ipr_*}\,.
\ea
\end{subequations}
The fluxes will then be expressed in terms of the amplitudes $\slmw{Z}^{H/\infty}$, whose explicit definitions we provide here for completeness:
\begin{subequations}
\ba
&&\slmw{Z}^{H}=\frac{1}{2i\omega B^{\mathrm{inc}}}\int_{r_1}^{\infty}\slmw{R}^{in}\,\slmw{T}\,A_5^{-2}dr\,,\\
&&\slmw{Z}^{\infty}=\frac{B^{\mathrm{trans}}}{2i\omega B^{\mathrm{inc}}C^{\mathrm{trans}}}\int_{r_1}^{\infty}\slmw{R}^{up}\,\slmw{T}\,A_5^{-2}dr\,. \nonumber \\
\ea
\end{subequations}
\subsection{Fluxes at infinity}
For a circular equatorial orbit, the periodic motion of the secondary makes the frequency spectrum discrete as $\omega_m=m\Omega$, and the mode amplitudes can be written in terms of delta functions as
\begin{subequations}\label{eq:discrete_amplitudes}
\begin{align}
Z^H_{lm\omega} &\equiv Z^H_{lm\omega}\,\delta(\omega-\omega_m)\\
Z^{\infty}_{lm\omega} &\equiv Z^{\infty}_{lm\omega}\,\delta(\omega-\omega_m)\,.
\end{align}
\end{subequations}
In the limit of $r\rightarrow \infty$ the perturbed Weyl scalar $\Psi_4^{(1)}$ can be related to double time derivatives of GW perturbations in the following manner,
\be\label{eq:psi4_strain_infinity}
\Psi_4^{(1)}\rightarrow \frac{1}{2}\lb \ddot{h}_+-i \ddot{h}_{\times}\rb\,.
\ee
The energy flux of GWs at infinity is expressed in terms of a short-wavelength average of perturbations using the Isaacson approach~\cite{Isaacson:1968hbi}, namely
\begin{equation}
\label{eq:isaacson_flux_infinity}
\left(\frac{dE}{dA\,dt}\right)^{\infty}_{\mathrm{GW}}
=
\frac{1}{16\pi}
\left\langle
\left(\frac{\partial h_+}{\partial t}\right)^2
+
\left(\frac{\partial h_\times}{\partial t}\right)^2
\right\rangle .
\end{equation}
Then, using Eq.~\eqref{eq:isaacson_flux_infinity} along with the decomposition of $\Psi_{(-2)}$ in Eq.~\eqref{eq:psi_fourier}, the Teukolsky radial function in Eq.~\eqref{eq:R_infinity_amplitude}, discrete mode amplitudes Eqs.~\eqref{eq:discrete_amplitudes}, and~\eqref{eq:psi4_strain_infinity}, and integrating over a sphere at infinity, the energy flux becomes
\begin{equation}
\label{eq:energy_flux_infinity}
\dot{E}_{\mathrm{GW}}^{\infty}
=
\sum_{l,m}\frac{|Z^H_{lm\omega}|^2}{4\pi\omega_m^2}\,.
\end{equation}
Above we used the normalization of the spin-weighted spheroidal harmonics at fixed real $\omega$~\cite{Pound:2021qin}:
\begin{align}
&\int_0^{2\pi}\!d\phi\int_0^\pi\!d\theta\,\sin\theta\,
S_{lm\omega}(\theta)\,S^{*}_{l'm'\omega}(\theta)\nonumber\\
&\quad\times e^{i(m-m')\phi}
=\delta_{ll'}\delta_{mm'}\,.
\label{eq:spheroidal_normalization}
\end{align}

\subsection{Fluxes through horizon}\label{sec:horizon_flux}
To determine the energy flux radiated into the horizon, we follow the approach of Teukolsky and Press~\cite{Teukolsky:1974yv}, which is built on the area theorem of Hawking and Hartle~\cite{Hawking:1972hy}. We compute the rate of change of the horizon area from the change in the intrinsic parameters of the BH and also from the shear of the horizon generators. The latter involves the perturbed Weyl scalar $\Psi_0^{(1)}$ which needs to be related to $\Psi_4^{(1)}$ at the end through the Teukolsky-Starobinsky identity.

Setting $dt=dr=0$ and $r=r_1$ in the metric in Eq.~\eqref{eq:PK_metric}, we find the line element on the horizon, which is integrated over the surface to give the area 
\be\label{eq:horizon_area}
A=4\pi (r_1^2+a^2)\,.
\ee
The physical outermost horizon $r_1$ is a root of $A_5=0$ and depends on $M$, $a$, and the PK parameters $\alpha_{5n}$. A change in the area is then given by
\be
dA=(\partial_E A)\,dE+(\partial_J A)\,dJ\,,
\ee
where $E$ and $J$ are the energy and angular momentum of the BH. We ignore the variation of the non-Kerr parameters and keep the dimensionless $\alpha_{5n}$ fixed\footnote{At least for braneworld BHs, the additional parameters depend on the bulk geometry, which we take as fixed~\cite{Chakraborty:2021gdf}}. Taking the derivative of the above equation, one can find $\partial_E A$ and $\partial_J A$. The energy and angular momentum of a PK BH, $E(M,a)$ and $J(M,a)$, are given in Appendix~\ref{app:komar} using a Komar approach. The PK metric is stationary and axisymmetric. Hence, a wave mode with frequency $\omega$ and azimuthal number $m$ changes the angular momentum and energy of the BH in the ratio $dJ=(m/\omega)\,dE$~\cite{Teukolsky:1974yv,Bekenstein:1973mi}. The rate of change of the area per unit solid angle then becomes
\be\label{eq:dAtodE}
\frac{d^2A}{dt\, d\Omega}=\mathcal{A}_{m\omega}\,\frac{d^2E}{dt\,d\Omega}\,.
\ee
Here $\mathcal{A}_{m\omega}\equiv\partial_E A+(m/\omega)\,\partial_J A$ is the change in area per unit energy absorbed through a mode of frequency $\omega$ and azimuthal number $m$, and does not depend on $l$. For  circular orbits considered here, $\omega=m\Omega$, so $m/\omega=1/\Omega$ and $\mathcal{A}_{m\omega}$ takes the same value for all modes at a given orbital radius. 

The area growth can also be read off from the geometry of the horizon. GWs falling into the BH induce shear in the null generators of the horizon, which causes the horizon area to grow at second order in the perturbation. In Appendix~\ref{app:horizon_area}, we generalize the derivation of Hawking and Hartle to the PK metric and find
\be\label{eq:dA_Psi0_main}
\frac{d^2A}{dt\,d\Omega}=\lim_{r\to r_1}\frac{A_5^4\,|\Psi_0^{(1)}|^2}{16\,\epsilon_\hh\,(r_1^2+a^2)^3\,(4\epsilon_\hh^2+p^2)}\,,
\ee
where $p$ is given in Eq.~\eqref{eq:pDef} and $\epsilon_\hh=A_5'(r_1)/[4(r_1^2+a^2)]$ is the spin coefficient $\epsilon$ on the horizon in the Hartle-Hawking tetrad.

Equation~\eqref{eq:dA_Psi0_main} requires us to know $\Psi_0^{(1)}$ near the horizon, for which we have not solved a Teukolsky-like equation. For a PK BH, $\Psi_0^{(1)}$ satisfies a slightly different radial equation compared to $\Psi_4^{(1)}$. The radial function $R_{(+2)}$ of $\Psi_0^{(1)}$ obeys the following equation (see e.g. Eq.~(3.41) of Ref.~\cite{Guo:2023wtx})
\ba\label{eq:Rad_Psi0}
&&A_5^{-2}\frac{d}{dr}\lb A_5^{3}\frac{dR_{(+2)}}{dr}\rb+\bigg[8ir\omega+\frac{K^2-2iKA_5'}{A_5}\nonumber\\
&&\qquad-4\lb 1-\frac{A_5''}{2}\rb-\lambda_{(+2)}\bigg]R_{(+2)}=0\,,
\ea
where $\lambda_{(+2)}$ is the separation constant for spin weight $s=+2$. The term $4(1-A_5''/2)$ is new from the corresponding equation for $s=-2$ and vanishes only in the Kerr limit. This term, however, does not change the asymptotic solutions. Near infinity, the term falls off at least as $r^{-3}$ and is negligible. Near the horizon, writing Eq.~\eqref{eq:Rad_Psi0} in the form of Eq.~\eqref{eq:TeukRadY} adds the term $2A_5(A_5''-2)/(r^2+a^2)^2$ to the potential, which vanishes at $r=r_1$. The ingoing solution therefore has the same form as in Kerr: $R_{(+2)}\sim A_5^{-2}e^{-ipr_*}$. Then, similar to Eq.~\eqref{eq:R_infinity_amplitude}, a single mode of $\Psi_0^{(1)}$ near the horizon can be written as
\be\label{eq:Psi0_horizon}
\Psi_0^{(1)}\to{}_{2}Z^{\infty}_{lm\omega}\,A_5^{-2}\,e^{-ipr_*}\,{}_{2}S_{lm\omega}(\theta)\,e^{i(m\phi-\omega t)}\,.
\ee
Here ${}_{2}Z^{\infty}_{lm\omega}$ is the horizon amplitude and ${}_{2}S_{lm\omega}$ the spin-weighted spheroidal harmonic corresponding to spin $s=+2$.

Next, we substitute Eq.~\eqref{eq:Psi0_horizon} into Eq.~\eqref{eq:dA_Psi0_main} and equate the result with Eq.~\eqref{eq:dAtodE}. Integrating over the sphere with the normalization in Eq.~\eqref{eq:spheroidal_normalization}, we find the energy flux radiated into each mode as
\be\label{eq:horizon_flux_s2}
\dot E^{H}_{lm}=\frac{|{}_{2}Z^{\infty}_{lm\omega}|^2}{16\,\mathcal{A}_{m\omega}\,\epsilon_\hh\,(r_1^2+a^2)^3\,(4\epsilon_\hh^2+p^2)}\,.
\ee

The final step is to relate the horizon amplitude corresponding to spin $+2$ in the above equation to the one corresponding to $s=-2$, because we have computed the latter in terms of the source mode. For Kerr BH, the two amplitudes are related by the Teukolsky-Starobinsky identity.  Generalization of the identity for a modified BH metric is expected to be complicated and we use the Kerr result here for simplicity~\cite{Teukolsky:1974yv} \footnote{The Teukolsky-Starobinsky identity for Kerr has been generalized to Kerr-Newman in~\cite{Watarai:2025bid}.}:
\ba\label{eq:TSIdentity}
C_{\mathrm{TS}}\,{}_{2}Z^{\infty}_{lm\omega}&=&64\,(2Mr_{+})^4\,ip\,(p^2+4\epsilon_\hh^2)\nonumber\\
&&\times(-ip+4\epsilon_\hh)\,Z^{\infty}_{lm\omega}\,.
\ea
Here $r_+=M+\sqrt{M^2-a^2}$ is the outer horizon of a Kerr BH with the same $M$ and $a$ while
\ba\label{eq:TSconstant}
|C_{\mathrm{TS}}|^2&=&\left[(\lambda+2)^2+4am\omega-4a^2\omega^2\right]\nonumber\\
&&\times\left[\lambda^2+36am\omega-36a^2\omega^2\right]\nonumber\\
&&+(2\lambda+3)\left(96a^2\omega^2-48am\omega\right)\nonumber\\
&&+144\,\omega^2(M^2-a^2)\,,
\ea
with $\lambda$ representing the separation constant in Eq.~\eqref{eq:Mod_Rad}\footnote{For quasicircular orbits around a spinning BH, the horizon flux in GR enters at 2.5PN order relative to the leading flux at infinity~\cite{Tagoshi:1997jy}. Given the horizon flux is already subleading, PK corrections to the Teukolsky-Starobinsky identity and subsequent effects on the horizon flux will have a small effect on the accumulated phase.}. Finally, combining Eqs.~\eqref{eq:horizon_flux_s2} and \eqref{eq:TSIdentity}, and summing over modes, we arrive at the energy flux into the horizon,
\ba\label{eq:horizon_flux}
\dot{E}_{\mathrm{GW}}^{H}&=&\sum_{l,m}\frac{256\,(2Mr_{+})^8\,p^2}{|C_{\mathrm{TS}}|^2\,\epsilon_\hh\,\mathcal{A}_{m\omega}\,(r_1^2+a^2)^3}\nonumber\\
&&\times\left(p^2+4\epsilon_\hh^2\right)\left(p^2+16\epsilon_\hh^2\right)|Z^{\infty}_{lm\omega}|^2\,.
\ea
As a check, for a Kerr BH, the first law gives $\mathcal{A}_{m\omega}=4\pi p/(\epsilon_\hh\,\omega)$, and Eq.~\eqref{eq:horizon_flux} reduces to the familiar result $\dot{E}_{\mathrm{GW}}^{H}=\sum_{l,m}\alpha_{lm}|Z^{\infty}_{lm\omega}|^2/(4\pi\omega^2)$, with $\alpha_{lm}$ given in Eq.~(4.17) of Ref.~\cite{Hughes:1999bq}. Together with Eq.~\eqref{eq:energy_flux_infinity}, Eq.~\eqref{eq:horizon_flux} gives the total flux that we use to construct inspirals and accumulated phases in the next section.
\section{Gravitational wave phase and constraints on example BHs}\label{sec:phase}
Using the rate of change of orbital energy of the binary and radiated fluxes of  GWs, we next compute the GW phase in the adiabatic approximation. Following the notation of Ref.~\cite{Piovano:2020zin}, let us introduce the dimensionless quantities $\hat r=r/M$, $\hat{t}=t/M$, $\hat a=a/M$, $\hat E =E/\mu$, and $\hat \Omega=M \Omega$. Using such dimensionless quantities is advantageous for numerical purposes.
The adiabatic approximation means that the time scale for change in orbital separation (or the emission timescale) is much longer than the orbital period of the binary. In other words~\cite{Piovano:2020zin,Hinderer:2008dm},
\be
\frac{2\pi}{\hat \Omega}\ll \hat r \left |\frac{d\hat r}{d \hat t}\right |^{-1}\,.
\ee
Let us also introduce the \emph{normalized} GW flux as 
\be\label{eq:normalized_flux}
\m F=\frac{1}{q}\left[\left(\frac{d\hat E}{d\hat t}\right)^H_{\mathrm{GW}}+\left(\frac{d\hat E}{d\hat t}\right)^{\infty}_{\mathrm{GW}}\right]\,,
\ee
where $q$ is the mass ratio.
Since $d\hat E/d\hat t=q^{-1}dE/dt$, and $dE/dt\propto q^2$ to leading order, the normalized GW flux is independent of the mass ratio. With appropriate rescaling, energy fluxes at infinity and the horizon in the above equation can be found from Eqs.~\eqref{eq:energy_flux_infinity} and~\eqref{eq:horizon_flux}. We keep flux modes up to $l_{\max}=11$; we discuss this choice of mode truncation in Appendix~\ref{app:trunc}. We can then find the orbital evolution from the energy-balance law as
\ba\label{eq:trajectory}
\frac{d\hat r}{d\hat t}=-q\m F (r)\left(\frac{d\hat E}{d\hat r}\right)^{-1}\,.
\ea
Using $\hat r (\hat t)$ from the above equation, the orbital phase $\Phi$ can be derived from the following equation:
\ba\label{eq:phase}
\frac{d\Phi}{d\hat t}=\hat\Omega (\hat r (\hat t))\,.
\ea
The GW phase corresponding to the leading quadrupolar mode is then $\Phi_{\mathrm{GW}}=2\Phi$.

We now proceed to the discussion of computing GW phases for BHs that can be mapped to the PK metric and their relevant parameter space. In particular, we choose to derive projected bounds on the braneworld, Hayward, Bardeen, and Ghosh BHs and use the leading, non-vanishing PK parameter $\alpha_{5i}$ for each BH. For the GW source, we choose EMRIs with a primary mass of $10^{6}M_{\odot}$ and a secondary with $30 M_{\odot}$. The example cases we consider, the corresponding non-Kerr parameters, and the PK parameters are listed in Table~\ref{tab:constraints}. In particular, we choose the dimensionless BH spin of $\hat a = 0.1$ to ensure that the truncation error in the flux is smaller than the PK correction (see Appendix~\ref{app:trunc}). For all the BH examples, we restrict ourselves to positive non-Kerr parameters. For each example BH, we choose a range of non-Kerr parameters that allow the existence of at least one  physical horizon and prograde ISCO outside the horizon. This translates into $\gH/M\in[0,0.9]$, $\gB/M\in[0,0.6]$, and $k/M\in[0,0.45]$ for Hayward, Bardeen, and Ghosh BHs, respectively. For braneworld, on the other hand, the horizon and ISCO always exist for $Q\geq 0$, however, we consider a range of the dimensionless tidal charge of $Q\in[0,0.9]$ similar to Ref.~\cite{Rahman:2022fay}.

\begin{table*}
\begin{ruledtabular}
\begin{tabular}{lclcc}
BH model & Non-Kerr parameter & PK parameter & Current bounds & EMRI bounds (this work) \\
\hline \\[-8pt]
\multirow{2}{*}{Braneworld~\cite{Aliev:2005bi}} & Dimensionless tidal charge & \multirow{2}{*}{$\alpha_{52}=-Q$} & \multirow{2}{*}{$4 \times 10^{-3}$ (radio)~\cite{Neves:2020doc}} & $ 3.7\times10^{-4}$ (1yr)   \\
&$Q$&&  & $1.4\times10^{-5}$ (3yr)  \\ %
\hline \\[-8pt]
\multirow{2}{*}{Hayward~\cite{Hayward:2005gi}}  & Regularity parameter & \multirow{2}{*}{$\alpha_{54}=2\gH^3/M^3$} & \multirow{2}{*}{0.7 (radio)~\cite{Kumar:2020yem}} & $2.1\times10^{-1}$ (1yr) \\
&$\gH/M$&& & $6.4\times10^{-2}$ (3yr)   \\[3pt]  \hline \\[-8pt] %
\multirow{3}{*}{Bardeen~\cite{Bardeen_proceedings}} & Regularity parameter & \multirow{3}{*}{$\alpha_{53}=3\gB^2/M^2$} & 0.17 (X-ray)~\cite{Bambi:2014nta} & $2.7\times10^{-2}$ (1yr) \\
&$\gB/M$&& 0.3 (radio)~\cite{Kumar:2020yem} & $4.9\times10^{-3}$ (3yr)  \\
& & & 0.23 (GW)~\cite{Das:2026lnk}  & \\ [3pt] \hline \\[-8pt] %
\multirow{2}{*}{Ghosh~\cite{Ghosh:2014pba}}     & Mass-profile parameter & \multirow{2}{*}{$\alpha_{52}=2k/M$} & 0.32 (radio)~\cite{EventHorizonTelescope:2022xqj,Vagnozzi:2022moj,EventHorizonTelescope:2020qrl} & $1.9\times10^{-4}$ (1yr) \\
&$k/M$&& 0.04 (GW)~\cite{Das:2026lnk} & $7.1\times10^{-6}$ (3yr)  \\
\end{tabular}
\end{ruledtabular}
\caption{Current and projected constraints on example beyond-Kerr BHs with the mapping between the leading PK metric parameter and a non-Kerr parameter. 
For projected GW bounds with EMRIs, each constraint corresponds to a dephasing of one radian over three years or one year of LISA observation, where we extract the one-year constraints from the first year of the same three-year inspirals. We have chosen binary parameters as spin $\hat a\equiv a/M=0.1$,  primary mass $M=10^6\,M_\odot$, and secondary with $\mu=30\,M_\odot$. For each case, the initial GW frequency is taken as  $f_0\simeq1.2\,\mathrm{mHz}$.}
\label{tab:constraints}
\end{table*}

The procedure for computing GW phase and dephasing for any example case is the following. For any particular non-Kerr value, we compute orbital phase as a function of time (with the initial condition of $\Phi(\hat t=0)=0$) by solving Eqs.~\eqref{eq:trajectory}--\eqref{eq:phase}. We start the orbit at a fixed initial GW frequency of a quadrupolar mode $f_0\simeq 1.2$ mHz and evolve the orbit for either 1 year or 3 years to compute the accumulated final GW phase.  We then consider the corresponding Kerr inspiral by setting the non-Kerr parameter to zero, evolve the inspiral starting at the same initial GW frequency, and compute the accumulated phase $\Phi_{\mathrm{GW,Kerr}}$. The quantity $\Delta \Phi_{\mathrm{GW}}=\left|\Phi_{\mathrm{GW}}-\Phi_{\mathrm{GW, Kerr}}\right|$ is the dephasing that LISA is expected to detect with a threshold that depends on the signal-to-noise ratio, which in this paper we take as $1$ radian. We repeat the computation of dephasing with a range of non-Kerr parameters, and then use a polynomial fit to find the value of such parameter that gives $1$ radian dephasing with a 1 year or 3 years of observation~\footnote{We use the Interpolation function of Mathematica with an interpolation order of 3 for this purpose.}.

\begin{figure*}
\centering
\includegraphics[width=\textwidth]{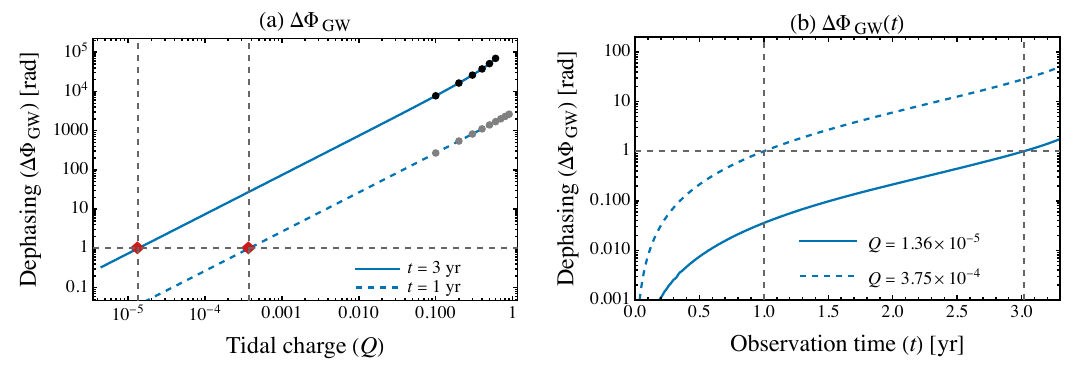}
\caption{\textbf{Braneworld BHs.}
Dephasing of the quadrupolar mode ($\Delta\Phi_{\mathrm{GW}}$) for braneworld BHs 
with respect to a Kerr inspiral ($Q=0$). Panel (a) shows $\Delta\Phi_{\mathrm{GW}}$ after three years (solid line) and one year (dashed line) of observation against dimensionless tidal charge $Q$ on logarithmic axes. All inspirals start at the same initial GW frequency, $f_0\simeq1.2\,\mathrm{mHz}$, and are evolved adiabatically with fluxes summed up to $l_{\max}=11$, for $\hat a=0.1$, $M=10^6\,M_\odot$, and $\mu=30\,M_\odot$. Black and gray dots are numerical data. The solid and dashed curves interpolate these points together with the Kerr value $\Delta\Phi_\mathrm{GW}=0$ at $Q=0$, which is not shown on the logarithmic axes. The red diamonds show the smallest tidal charges that give the threshold dephasing of $1$~radian: $Q=1.36\times10^{-5}$ for three years and $Q=3.75\times10^{-4}$ for one year of observation. Panel (b) shows $\Delta\Phi_{\mathrm{GW}}$ against observation time for these two values of $Q$, which verifies that dephasing reaches $1$~radian at $t\simeq3.02$~yr and $t\simeq1.00$~yr, respectively.}
\label{fig:Braneworld_Dephasing}
\end{figure*}

\begin{figure*}
\centering
\includegraphics[width=\textwidth]{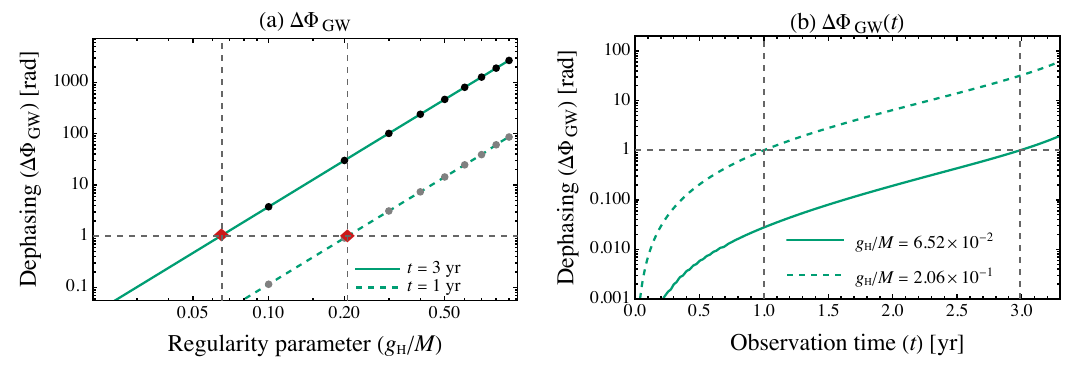}
\caption{\textbf{Hayward BHs.} Same as Fig.~\ref{fig:Braneworld_Dephasing} but for Hayward BHs. We achieve constraints of $\gH/M=0.0652$ and $\gH/M=0.206$ for three years and one year of observation, respectively.}
\label{fig:Hayward_Dephasing}
\end{figure*}

\begin{figure*}
\centering
\includegraphics[width=\textwidth]{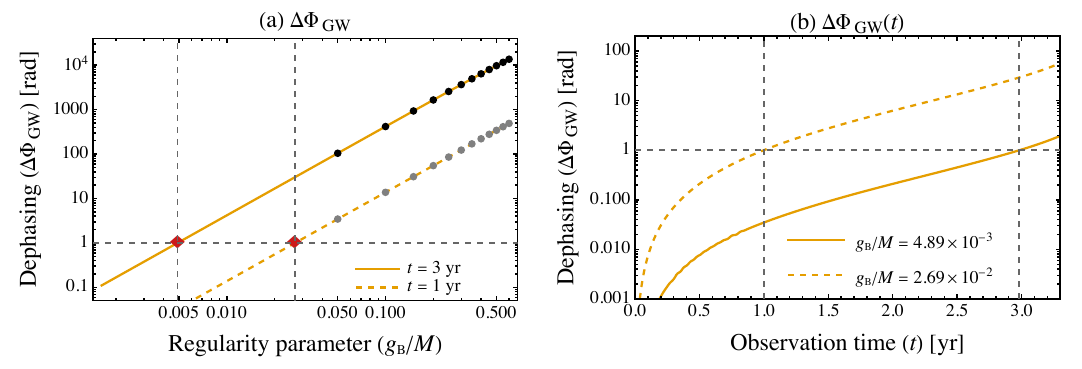}
\caption{\textbf{Bardeen BHs.} Same as Fig.~\ref{fig:Braneworld_Dephasing} but for Bardeen BHs. Three years and one year of observation can give constraints of $\gB/M=4.89\times10^{-3}$ and $\gB/M=2.69\times10^{-2}$, respectively, on the regularity parameter.}
\label{fig:Bardeen_Dephasing}
\end{figure*}

\begin{figure*}
\centering
\includegraphics[width=\textwidth]{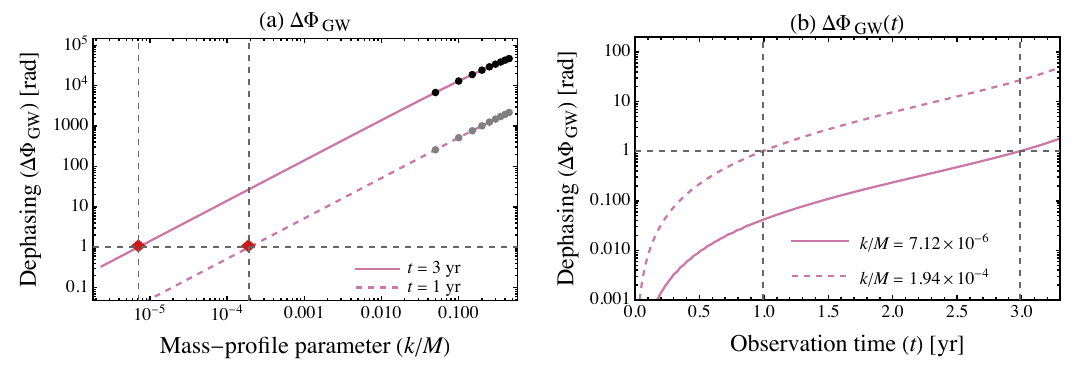}
\caption{\textbf{Ghosh BHs.} Same as Fig.~\ref{fig:Braneworld_Dephasing} but  for Ghosh BHs. Constraints of $k/M=7.12\times10^{-6}$ and $k/M=1.94\times10^{-4}$ are achieved on the mass profile parameter from three years and one year of observation, respectively.}
\label{fig:Ghosh_Dephasing}
\end{figure*}

The dephasings and constraints computed using the above procedure are presented in Figs.~\ref{fig:Braneworld_Dephasing}--\ref{fig:Ghosh_Dephasing} for the four example cases, for both three years and one year of observation. In panel (a) of each figure, we present the dephasing against the non-Kerr parameter for one-year and three-year observations, which we interpolate to find the constraint. In panel (b), we show the dephasing against time for the value of the non-Kerr parameter corresponding to the constraint, which confirms that the accumulated dephasing reaches $1$~radian after three years (one year) of observation. The overall trend of how the dephasing grows against non-Kerr parameters or the observation time is  similar for all the example BH cases.

Constraints on each example BH from EMRIs are summarized in Table~\ref{tab:constraints}. We note that the bounds are strongest for braneworld and Ghosh BHs, followed by Bardeen BHs, while they are weakest for Hayward BHs. This is because the leading non-vanishing PK parameter for the first two BHs is $\alpha_{52}$, while those for the third and fourth BHs are $\alpha_{53}$ and $\alpha_{54}$, respectively. Deviations from Kerr are larger for corrections entering the metric function $A_5$ at lower order in the $M/r$ expansion (namely, smaller $n$ for $\alpha_{5n}$). For both braneworld and Ghosh BHs, the leading PK parameter is $\alpha_{52}$, though its sign differs between the two models, as $\alpha_{52} = -Q = 2(k/M)$. Nevertheless, the EMRI bounds on the two models differ approximately by a factor of 2, suggesting that the bounds are primarily determined by the magnitude of the correction term rather than its sign. We also note that the bounds on braneworld and Ghosh BHs are most sensitive to changes in the observation time.

For the braneworld and Hayward BH, our bounds are weaker than previous EMRI estimates. Using the same dephasing criterion over one year of observation, Ref.~\cite{Kumar:2025jsi} found $|Q|\lesssim10^{-5}$--$10^{-6}$, depending on the orbital eccentricity. On the other hand, our one-year bound, which we extract from the first year of the same three-year inspirals, is $3.7\times10^{-4}$. Using the mismatch between waveforms, Ref.~\cite{Rahman:2022fay} estimated that LISA could detect a tidal charge as small as $Q\sim\mathcal{O}(10^{-6})$, about an order of magnitude below our three-year bound. However, our setup differs from theirs in a few ways. We focus on quasicircular orbits starting at the same initial frequency for all BH models and evolve them over three years of observation\footnote{A similar setting has been used in Refs.~\cite{Piovano:2020ooe,Mitra:2025tag} where the inspirals start at a fixed initial GW frequency.}. As a result, we start the inspirals at a wider orbit to ensure that the orbits cover three years of observation before reaching the ISCO. On the other hand, Refs.~\cite{Kumar:2025jsi,Rahman:2022fay} start much closer to the ISCO, where the PK correction is larger. Additionally, Ref.~\cite{Kumar:2025jsi} finds that the bound tightens further with orbital eccentricity, which we ignore in this work. For the Hayward BH, our three-year bound corresponds to $(\gH/M)^3\lesssim2.7\times10^{-4}$, comparable to the Fisher-matrix uncertainty found in Ref.~\cite{Zhang:2026lrd} for eccentric EMRIs after one year of observation.

Table~\ref{tab:constraints} also presents existing bounds on the example BHs from observations of BH images with radio~\cite{EventHorizonTelescope:2022xqj,Vagnozzi:2022moj,EventHorizonTelescope:2020qrl}, thermal spectrum of an accretion disk with X-ray~\cite{Bambi:2014nta}, and binary BH mergers with GWs~\cite{Das:2026lnk}, while Fig.~\ref{fig:bounds_summary} presents a visual comparison of EMRI and existing bounds. Most of these existing bounds are of $\mathcal{O}(1)$ on dimensionless non-Kerr parameters. Our results show that future LISA observations of GWs from EMRIs can place bounds on the example BHs that are stronger than the existing bounds by one to three orders of magnitude.

\section{Conclusions}\label{sec:conclusions}
In this paper, we considered EMRIs in which the geometry of the central BH is described by the refined parameterized non-Kerr metric of Ref.~\cite{Yagi:2023eap}. We focused on the restricted class of this metric that is Petrov type D, where a single radial function $A_5(r)$ encodes all deviations from Kerr. For such a metric, the master Teukolsky-like equation separates into radial and angular equations~\cite{Guo:2023wtx}. The angular equation is the same as in Kerr and the solutions are given by spin-weighted spheroidal harmonics. The radial equation, on the other hand, is a modification of the Kerr one, with $A_5$ and its radial derivative replacing $\Delta_K$ and $\Delta_K'=2(r-M)$, respectively. Because the PK metric generalizes the Kerr function $\Delta_K$ to $A_5$, many features of the Kerr problem carry over. Similar to a Kerr BH, the radial equation has a long-range potential. To make numerical integration stable, we cast the radial equation into a Sasaki--Nakamura equation, which makes the potential short-ranged. The asymptotic solutions at the horizon and at infinity also take forms similar to those in Kerr. Hence, the standard procedure for a Kerr case (spin-weighted spheroidal harmonics, Green's-function solutions, and mode-sum fluxes) applies with small non-Kerr modifications. Using solutions to the radial equation, we computed the energy fluxes at infinity and through the horizon. We then used these fluxes to evolve adiabatic inspirals and computed GW dephasing with respect to Kerr inspirals.

Using a dephasing of 1~rad as the criterion for detectability with LISA, we find constraints on the PK parameters $\alpha_{52}$, $\alpha_{53}$, and $\alpha_{54}$, which enter $A_5$ at orders $(M/r)^2$, $(M/r)^3$, and $(M/r)^4$, respectively, relative to the leading term of $r^2$. The constraints weaken as the order of the PK parameter increases: over three years of observation, we find $|\alpha_{52}|\lesssim 1.4\times10^{-5}$, while $\alpha_{53}\lesssim 7.2\times10^{-5}$ and $\alpha_{54}\lesssim 5.3\times10^{-4}$. The constraints also depend on the observation time: extending the observation from one to three years tightens the bounds on the PK parameters by roughly an order of magnitude. These bounds propagate to the parameters of the example BHs through the mapping in Table~\ref{tab:constraints}. To the best of our knowledge, bounds on Bardeen and Ghosh BHs found in this paper are the first EMRI forecasts for these models. All of these EMRI estimates are much tighter than current bounds from radio, X-ray, and GW observations by one to three orders of magnitude. This demonstrates LISA's strong potential to probe the nature of BH spacetimes and place stringent constraints on deviations from Kerr.

Finally, we comment on the limitations of our analysis and potential avenues for future work. We used dephasing to constrain BH models, which ignored detector noise. A more robust forecast can come from waveform mismatch~\cite{Rahman:2022fay} or a parameter-estimation analysis, such as a Fisher-matrix or Bayesian study~\cite{Barack:2006pq,Zhang:2026lrd}, with a broader survey of parameter space. Such an analysis would also provide the correlations between the PK parameters and the other source parameters, which can be significant~\cite{Xin:2018urr}. Furthermore, we restricted our analysis to quasicircular equatorial orbits while constructing EMRI waveforms for the PK spacetime with eccentric orbits would be a natural extension. It would also be interesting to go beyond the inspiral and construct inspiral-transition-plunge waveforms in the PK spacetime, similar to the recent Kerr-Newman study of Ref.~\cite{Watarai:2025bid}. Although we considered only four example BH models, our analysis can be readily extended to other BH spacetimes. For example, one can identify which of the various BH models recently studied in~\cite{Das:2026lnk} belong to the PK class and derive projected bounds on their parameters from EMRI observations. Finally, we relied on GR field equations with the binary being the only source. Additional fields, such as scalar or vector fields, supporting the deformation of the background would modify the perturbation equations and could carry energy away from EMRIs. It would be interesting to explore how additional fields can be incorporated for EMRI studies of example BHs in this paper. For example, Hayward BHs are known to be solutions to field equations in a certain class of scalar-tensor theories~\cite{Babichev:2020qpr,Mukohyama:2023xyf}. We leave these studies for future work.

\begin{acknowledgments}
S.T. thanks Mostafizur Rahman for making comparisons with his calculations in the early stage of this work. S.T. also thanks Takahiro Tanaka and the theoretical astrophysics group at Kyoto University for their hospitality during a visit where part of this work was carried out. 
S.~T. acknowledges partial support from NSF Grant No.~PHY-2409604. A.M. acknowledges support from the SMARTS-UP International Mobility Scholarship of Université Paris Cité for the 2025-2026 academic year. K.Y. acknowledges support from NSF Grant PHY-2309066 and PHY-2339969. The \textit{Mathematica} notebooks accompanying Ref.~\cite{Lo:2023fvv} were helpful in constructing the Sasaki--Nakamura transformations in this work. OpenAI's ChatGPT and Anthropic's Claude were used to modify the authors' original notebooks for faster flux computation, as well as to assist with plotting, \LaTeX{} formatting of equations, and grammar checking. This work makes use of the Black Hole Perturbation Toolkit~\cite{BHPToolkit}. 
\end{acknowledgments}

\appendix
\section{Derivation of the modified Teukolsky equation}\label{app:mod_teuk}
In this appendix, we present the derivation of the modified Teukolsky equation in a type-D PK BH background following the procedure outlined in Ref.~\cite{Guo:2023wtx}. We decompose all quantities into background and first-order perturbations, adopting the notation where superscripts $(0)$ and $(1)$ denote the background and perturbation, respectively. For example, the Weyl scalar $\Psi_4$ is expressed as $\Psi_4^{(0)}+\Psi_4^{(1)}$. Our background metric satisfies the following conditions for the NP variables:
\ba\label{eq:background_identities1}
&\kappa^{(0)}=\lambda^{(0)}=\sigma^{(0)}=\nu^{(0)}=\epsilon^{(0)}=0\,,\\
&\Psi^{(0)}_0=\Psi^{(0)}_1=\Psi^{(0)}_3=\Psi^{(0)}_4=0\,,\\
&\Phi^{(0)}_{00}=\Phi^{(0)}_{01}=\Phi^{(0)}_{02}=\Phi^{(0)}_{12}=0\,.
\label{eq:background_identities2}
\ea

Let us derive the perturbation equation for $\Psi_{4}^{(1)}$.
Adopting a similar approach as in Teukolsky~\cite{Teukolsky:1973ha}, we first choose the following perturbed NP equations for $\Psi_{4}^{(1)}$:
\begin{align}
&(\delta+4 \beta-\tau)^{(0)} \Psi_4^{(1)}-(\Delta+4 \mu+2 \gamma)^{(0)} \Psi_3^{(1)} \nonumber\\
&\quad+3 \nu^{(1)} \Psi_2^{(0)}=(\bar{\delta}-\bar{\tau}+2 \bar{\beta}+2 \alpha)^{(0)} \Phi_{22}^{(1)} \nonumber\\
&\quad-(\Delta+2 \gamma+2 \bar{\mu})^{(0)} \Phi_{21}^{(1)}+2 \nu^{(1)} \Phi_{11}^{(0)}\,, \label{eq:eqTeuk1}\\
&(D+4 \epsilon-\rho)^{(0)} \Psi_4^{(1)}-(\bar{\delta}+4 \pi+2 \alpha)^{(0)} \Psi_3^{(1)} \nonumber\\
&\quad+3 \lambda^{(1)} \Psi_2^{(0)}=(\bar{\delta}-2 \bar{\tau}+2 \alpha)^{(0)} \Phi_{21}^{(1)} \nonumber\\
&\quad-(\Delta+2 \gamma-2 \bar{\gamma}+\bar{\mu})^{(0)} \Phi_{20}^{(1)}-2 \lambda^{(1)} \Phi_{11}^{(0)}\,, \label{eq:eqTeuk2}\\
&(\Delta+\mu+\bar{\mu}+3 \gamma-\bar{\gamma})^{(0)} \lambda^{(1)} \nonumber\\
&\quad-(\bar{\delta}+\pi-\bar{\tau}+\bar{\beta}+3 \alpha)^{(0)} \nu^{(1)}+\Psi_4^{(1)}=0\,. \label{eq:eqTeuk3}
\end{align}
Identities for background NP variables in Eqs.~\eqref{eq:background_identities1}--\eqref{eq:background_identities2} have already been substituted in the above equations. Next, we find it useful to consider the following commutation relation with constants $p$ and $q$, which is valid in a type-D PK background:
\ba
&&{[\Delta+(p+1) \gamma-\bar{\gamma}-q \mu+\bar{\mu}]^{(0)}(\bar{\delta}+p \alpha-q \pi)^{(0)}} \nonumber\\
&&\quad-[\bar{\delta}+(p+1) \alpha+\bar{\beta}-\bar{\tau}-q \pi]^{(0)}(\Delta+p \gamma-q \mu)^{(0)}=0\,.\nonumber \\
\ea
Applying $(\Delta+3 \gamma-\bar{\gamma}+4 \mu+\bar{\mu})^{(0)}$ to Eq.~\eqref{eq:eqTeuk2} and $(\bar{\delta}+3 \alpha+\bar{\beta}-\bar{\tau}+4 \pi)^{(0)}$ to Eq.~\eqref{eq:eqTeuk1}, subtracting from each other and using the above commutation relation with $p=2,\,q=-4$, one can remove the variable $\Psi_3^{(1)}$. The resultant equation is
\ba
&&[(\Delta+3 \gamma-\bar{\gamma}+4 \mu+\bar{\mu})(D+4 \epsilon-\rho)\nonumber\\
&&-(\bar{\delta}+3 \alpha+\bar{\beta}-\bar{\tau}+4 \pi)(\delta+4 \beta-\tau)]^{(0)} \Psi_4^{(1)} \nonumber\\
&&+\left(3 \Psi_2+2 \Phi_{11}\right)^{(0)}(\Delta+3 \gamma-\bar{\gamma}+4 \mu+\bar{\mu})^{(0)} \lambda^{(1)} \nonumber\\
&&-\left(3 \Psi_2-2 \Phi_{11}\right)^{(0)}(\bar{\delta}+3 \alpha+\bar{\beta}-\bar{\tau}+4 \pi)^{(0)} \nu^{(1)} \nonumber\\
&&=T_4-\lambda^{(1)} \Delta^{(0)}\left(3 \Psi_2+2 \Phi_{11}\right)^{(0)}\nonumber\\
&&\quad+\nu^{(1)} \bar{\delta}^{(0)}\left(3 \Psi_2-2 \Phi_{11}\right)^{(0)}\,,\label{eq:TeukIntermediate}
\ea
where, following Ref.~\cite{Teukolsky:1973ha}, we have defined $T_4$ as
\ba\label{eq:T4_Def}
T_4&=&(\Delta+3 \gamma-\bar{\gamma}+4 \mu+\bar{\mu})^{(0)}\left[(\bar{\delta}-2 \bar{\tau}+2 \alpha)^{(0)} \Phi_{21}^{(1)}\right.\nonumber\\
&&\left.-(\Delta+2 \gamma-2 \bar{\gamma}+\bar{\mu})^{(0)} \Phi_{20}^{(1)}\right]\nonumber\\
&&-(\bar{\delta}+3 \alpha+\bar{\beta}-\bar{\tau}+4 \pi)^{(0)}\left[(\bar{\delta}-\bar{\tau}+2 \bar{\beta}+2 \alpha)^{(0)} \Phi_{22}^{(1)}\right.\nonumber\\
&&\left.-(\Delta+2 \gamma+2 \bar{\mu})^{(0)} \Phi_{21}^{(1)}\right]\,.
\ea
Furthermore, we will implement the following background NP equations to further simplify Eq.~\eqref{eq:TeukIntermediate}:
\begin{align}
\Delta^{(0)}\left(3 \Psi_2-2 \Phi_{11}\right)^{(0)} =&-3 \mu^{(0)}\left(3 \Psi_2+2 \Phi_{11}\right)^{(0)}\nonumber\\
&+4(\mu+\bar{\mu})^{(0)} \Phi_{11}^{(0)},  \\
\bar{\delta}^{(0)}\left(3 \Psi_2+2 \Phi_{11}\right)^{(0)} = &-3 \pi^{(0)}\left(3 \Psi_2-2 \Phi_{11}\right)^{(0)} \nonumber\\
&- 4(\pi-\bar{\tau})^{(0)} \Phi_{11}^{(0)}. 
\end{align}
Using the above equations to the terms in the third and fourth lines of Eq.~\eqref{eq:TeukIntermediate} and moving the resultant terms to the right side, we arrive at
\begin{align}
&\Big[(\Delta+3 \gamma-\bar{\gamma}+4 \mu+\bar{\mu})(D+4 \epsilon-\rho)\nonumber\\
&- (\bar{\delta}+3 \alpha+\bar{\beta}-\bar{\tau}+4 \pi)(\delta+4 \beta-\tau)
- 3 \Psi_2 \Big]^{(0)} \Psi_4^{(1)}\nonumber\\
=&T_4- 4 \lambda^{(1)} \Big[(\Delta+\mu+\bar{\mu}) \Phi_{11} \Big]^{(0)}\nonumber\\
&\quad- 4 \nu^{(1)} \Big[(\bar{\delta}+\pi-\bar{\tau}) \Phi_{11} \Big]^{(0)}\nonumber\\
&\quad- 2 \Phi_{11}^{(0)} (\Delta+3 \gamma-\bar{\gamma}+\mu+\bar{\mu})^{(0)} \lambda^{(1)}\nonumber\\
&\quad- 2 \Phi_{11}^{(0)} (\bar{\delta}+3 \alpha+\bar{\beta}-\bar{\tau}+\pi)^{(0)} \nu^{(1)}.
\end{align}

In the case of a vacuum background in GR, at this stage, one achieves a decoupled equation for $\Psi_4^{(1)}$ due to the vanishing background Ricci quantity: $\Phi_{11}^{(0)}=0$. For the PK metric, additional perturbed variables $\nu^{(1)}$ and $\lambda^{(1)}$ remain, which we will remove using a \emph{gauge condition}. Such a gauge condition can be achieved using the freedom of tetrad rotations~\cite{Guo:2023wtx}. First, we add $-6\Lambda^{(0)}\Psi_4^{(1)}$ to both sides of the above equation and use Eq.~\eqref{eq:eqTeuk3} on the right side of the resultant equation, arriving at
\begin{align}
& \Big[(\Delta+3 \gamma-\bar{\gamma}+4 \mu+\bar{\mu})(D+4 \epsilon-\rho)\nonumber\\
&- (\bar{\delta}+3 \alpha+\bar{\beta}-\bar{\tau}+4 \pi)(\delta+4 \beta-\tau)\nonumber\\
&- 3 \Psi_2 - 6 \Lambda \Big]^{(0)} \Psi_4^{(1)}\nonumber\\
& = T_4 - 4 \lambda^{(1)} \Big[(\Delta+\mu+\bar{\mu}) \Phi_{11} \Big]^{(0)}\nonumber\\
&\quad - 2 \Big(\Phi_{11} - 3 \Lambda \Big)^{(0)} (\Delta+3 \gamma-\bar{\gamma}+\mu+\bar{\mu})^{(0)} \lambda^{(1)} \notag \\
&\quad - 4 \nu^{(1)} \Big[(\bar{\delta}+\pi-\bar{\tau}) \Phi_{11} \Big]^{(0)}\nonumber\\
&\quad -2 \Big(\Phi_{11} + 3 \Lambda \Big)^{(0)} (\bar{\delta}+3 \alpha+\bar{\beta}-\bar{\tau}+\pi)^{(0)} \nu^{(1)}.
\label{eq:TeukIntermediate2}
\end{align}
Next, we set the following gauge condition:
\begin{align}
&\frac{1}{2} \Big(\Phi_{11} - 3 \Lambda \Big)^{(0)} 
(\Delta+3 \gamma-\bar{\gamma}+\mu+\bar{\mu})^{(0)} \lambda^{(1)} \nonumber\\
&+ \lambda^{(1)} \Big[(\Delta+\mu+\bar{\mu}) \Phi_{11} \Big]^{(0)}\nonumber\\
& + \frac{1}{2} \Big(\Phi_{11} + 3 \Lambda \Big)^{(0)} 
(\bar{\delta}+3 \alpha+\bar{\beta}-\bar{\tau}+\pi)^{(0)} \nu^{(1)} \nonumber\\
&+ \nu^{(1)} \Big[(\bar{\delta}+\pi-\bar{\tau}) \Phi_{11} \Big]^{(0)} = 0\,.
\label{eq:omega3}
\end{align}
Using the above equation to Eq.~\eqref{eq:TeukIntermediate2}, we achieve the decoupled equation for $\Psi_4^{(1)}$ as
\begin{align}\label{eq:mod_teuk_app}
& \Big[(\Delta+3 \gamma-\bar{\gamma}+4 \mu+\bar{\mu})(D+4 \epsilon-\rho)\nonumber\\
&- (\bar{\delta}+3 \alpha+\bar{\beta}-\bar{\tau}+4 \pi)(\delta+4 \beta-\tau)\nonumber\\
&- 3 \Psi_2 - 6 \Lambda \Big]^{(0)} \Psi_4^{(1)}\nonumber\\
& = T_4\,.
\end{align}
While, in principle, one could choose the last term on the left side to be something else, $-6\Lambda^{(0)}\Psi_4^{(1)}$ gives a decoupled equation that can later be separated into angular and radial equations via separation of variables. 

For the term $T_4$ on the right side, due to the lack of field equations for the PK metric, we simply use the perturbed Einstein equations to express the perturbed Ricci tensors in terms of the stress-energy tensor of the source. In actuality, the field equations would be different from those of the Einstein equations and will depend on the specific theory under consideration.
\section{Behavior of the radial solution near the horizon and infinity}
\label{app:asymptotics_R}
In this appendix, we derive the asymptotic solutions of the modified radial Teukolsky equation~\eqref{eq:Mod_Rad} at radial infinity and near the outermost horizon, given in Eqs.~\eqref{eq:R_inf} and~\eqref{eq:R_Hor}. For the boundary condition at radial infinity, we follow a similar approach as in Ref.~\cite{Teukolsky:1973ha}, and introduce a new variable $Y=A_5^{-1}(r^2+a^2)^{1/2}R$ and transform Eq.~\eqref{eq:Mod_Rad} into the following equation:
\be\label{eq:TeukRadY}
\frac{d^2Y}{dr_*^2}+\tilde V(r)Y=0\,,
\ee
where
\be\label{eq:Vtilde_Teuk}
\tilde V=\frac{K^2+2i K A_5'-A_5  (\lambda +8 i r \omega )}{\left(a^2+r^2\right)^2}-\frac{dG}{dr_*}-G^2\,,
\ee
with 
\begin{equation}
\label{eq:G}
    G=\frac{rA_5}{\left(a^2+r^2\right)^2}-\frac{A_5'}{\left(a^2+r^2\right)}\,.
\end{equation} 
Here $r_*$ is the tortoise coordinate defined in Eq.~\eqref{eq:tortoise_def}.
Recall that the metric function $A_5$ is expanded around $r=\infty$ as
\be\label{eq:PKMetric}
A_5=r^2\left(1-\frac{2M}{r}+\frac{M\alpha_{51}}{r}+\ldots\right)\,.
\ee
Using the above expansion to Eq.~\eqref{eq:tortoise_def} and integrating $dr_*/dr$, one can easily check that $r_*\rightarrow \infty$ as $r\rightarrow \infty$. Let us further expand the potential $\tilde V (r)$ near radial infinity as
\be\label{eq:Vtilde_expand_infinity}
\tilde V=\omega^2-\frac{4i\omega}{r}+\mathcal O(r^{-2})\,, \quad r\rightarrow \infty\,.
\ee
Using the expansion of $\tilde V(r)$ above in Eq.~\eqref{eq:TeukRadY} as well as the WKB approximation, we can solve for $Y$ as 
\ba
Y&\sim& \frac{1}{\sqrt{\tilde V}}\exp\left[\mp i\int \sqrt{\tilde V}dr_*\right] \nonumber\\
&\sim& \exp[\mp i\omega r_*]\exp\left[\mp\int \frac{2}{r}dr_*\right]\,.
\ea
Changing the variable from $r_*$ to $r$ and performing the above integration, we find $Y\sim r^{\mp 2}e^{\mp i\omega r_*}$. This behavior implies the asymptotic solutions for $R$ in Eq.~\eqref{eq:R_inf}, which are the same as the asymptotic solutions for a Kerr BH. This is due to the fact that for both  $\tilde V$ in Eq.~\eqref{eq:Vtilde_expand_infinity} and the definition of the tortoise coordinate in Eq.~\eqref{eq:tortoise_def}, non-Kerr corrections appear at a subleading order in $1/r$.

To compute the radial solution $R(r)$ near the horizon of the PK BH, we first study the form of $A_5$ and the tortoise coordinate. Similar to the Kerr case, the PK metric has horizons at locations satisfying $A_5=0$ (which one can derive from the condition $g^{\mu\nu}\partial_{\mu}r\partial_{\nu}r=0$). However, the metric is a series expansion in $1/r$ asymptotically, and when written in a closed form, $A_5=0$ can have multiple roots depending on the number of the PK parameters we keep. $A_5$ can be conveniently written for any number of the PK parameters as,
\begin{align}
A_5(r)&=\frac{1}{r^{n-2}}(r-r_1)(r-r_2)\ldots (r-r_n)\nonumber\\
&=\frac{1}{r^{n-2}}\prod_{i=1}^n (r-r_i)\,.\label{eq:DeltaN}
\end{align}
Here $r_1,\,r_2,\ldots,\,r_n$ are the roots of $A_5=0$, which denote locations of horizons. We adopt the notation that $r_1$ is the largest root or the outermost horizon of the PK background metric. We will later need an expression for the radial derivative of $A_5$ at a particular horizon location $A_5(r_i)$, which is
\be\label{eq:A_5prime_ri}
A_5'(r_i)=\frac{1}{r_i^{n-2}}\m P_i\,, \quad \m P_i\equiv \prod_{j=1,j\neq i}^n (r_i-r_j)\,.
\ee
We also find that, in terms of the roots of $A_5=0$, a general solution of $r_*$ that satisfies Eq.~\eqref{eq:tortoise_def} can be expressed as
\ba\label{eq:rTorstar}
r_*=r+\sum_{i=1}^n \frac{r_i^{n-2}(r_i^2+a^2)}{\m P_i}\log\left(\frac{r-r_i}{\m C}\right)\,.
\ea
$\m C$ above is a constant with the dimension of mass, which is usually considered as $2M$ for Kerr. From the above relation between $r$ and $r_*$, it is easy to see that $r_*\rightarrow -\infty$ as $r\rightarrow r_1$.

Near the outermost horizon, the potential in Eq.~\eqref{eq:Vtilde_Teuk} can be expanded in a small expansion parameter $(r-r_1)$, and to leading order we obtain
\be\label{eq:Vtilde_Hor}
\tilde V=\left[p+\frac{i  A_5'(r_1)}{(a^2+r_1^2)}\right]^2+\m O(r-r_1)\,,
\ee
where $p$ is defined in Eq.~\eqref{eq:pDef}.

Using $\tilde V$ in Eq.~\eqref{eq:Vtilde_Hor} to Eq.~\eqref{eq:TeukRadY} and the WKB approximation, we find the asymptotic behavior of the rescaled radial function $Y$ near the outermost horizon as
\be\label{eq:Ytorst}
Y\sim e^{\pm i p r_*}\exp\left[\mp \frac{A_5'(r_1)}{(a^2+r_1^2)}r_*\right]\,.
\ee
Using Eqs.~\eqref{eq:A_5prime_ri}--\eqref{eq:rTorstar} to the above equation further yields 
\ba\label{eq:YatHor}
Y&&\sim e^{\pm ipr_*}e^{\mp \m A_1 r}\left(r-r_1\right)^{\mp 1}\prod_{i=2}^n \left(r-r_i\right)^{\mp \frac{\m A_1}{\m A_i}}\nonumber\\
&&\sim e^{\pm ipr_*}e^{\mp \m A_1 r}A_5^{\mp 1}r^{\mp (n-2)}\prod_{i=2}^n (r-r_i)^{\mp\left(\frac{\m A_1}{\m A_i}-1\right)}\,,\nonumber\\
\ea
where we defined
\be
\m A_i=\frac{A_5'(r_i)}{(a^2+r_i^2)}=\frac{\m P_i}{r_i^{n-2}(a^2+r_i^2)}\,.
\ee
In the second line of Eq.~\eqref{eq:YatHor}, the term depending on $A_5$ is crucial, since $A_5$ vanishes near $r=r_1$ and $Y$ either becomes singular or goes to zero. Such a behavior is similar to the case of a Kerr BH. Since the rest of the terms in the amplitude in Eq.~\eqref{eq:YatHor} can be taken as constant near the horizon, we find that as $r\rightarrow r_1$, $Y\sim A_5^{\mp 1}e^{\pm ipr_*}$, which yields the near-horizon solutions in Eq.~\eqref{eq:R_Hor}.
\section{Higher-order asymptotic solutions}
\label{app:higher-order-asymptotics}
In the numerical integration of the SN equation~\eqref{eq:GSN}, we impose boundary conditions at a large but finite radius and at a radius close to the horizon. To reduce the error this introduces, we include the subleading radial dependence of the asymptotic solutions, following Sec.~II~B~3 of Ref.~\cite{Lo:2023fvv}. 

Near infinity, we write the incoming and outgoing solutions as
\begin{align}
X^{\mathrm{in/out}}_{\infty}\sim{}& e^{\mp i\omega r_*}\biggl[1+\frac{\mathcal{A}_{\mathrm{in/out}}}{\omega r}\nonumber\\
&+\frac{\mathcal{B}_{\mathrm{in/out}}}{(\omega r)^2}+\frac{\mathcal{C}_{\mathrm{in/out}}}{(\omega r)^3}\biggr]\,.
\label{eq:app-X-inf}
\end{align}
Substituting Eq.~\eqref{eq:app-X-inf} into Eq.~\eqref{eq:GSN}, expanding in $1/r$, and solving order by order, we obtain the coefficients. The first two incoming coefficients are
\begin{align}
\mathcal{A}_{\mathrm{in}}&=\mathcal{A}_{\mathrm{in}}^{\mathrm{Kerr}}=-\frac{i}{2}(2+\lambda+2am\omega)\,,\label{eq:app-A-in}\\
\mathcal{B}_{\mathrm{in}}&=\mathcal{B}_{\mathrm{in}}^{\mathrm{Kerr}}+\frac{i}{4}\alpha_{51}M\omega(2am\omega-3)\,,\label{eq:app-B-in}
\end{align}
where the superscript Kerr denotes the value when all deformation parameters vanish, given in Eqs.~(106) and (107) of Ref.~\cite{Dolan:2008kf}. Since the SN potentials $\m F$ and $\m U$ in Eqs.~\eqref{eq:SN_Potential_F}--\eqref{eq:SN_Potential_U} are complex, the outgoing coefficients are not the complex conjugates of the incoming ones~\cite{Dolan:2008kf,Hughes:1999bq}. For real $\omega$, we find the outgoing coefficients are similarly related to ingoing coefficients to the Kerr case~\cite{Dolan:2008kf},
\begin{align}
\mathcal{A}_{\mathrm{out}}&=\mathcal{A}_{\mathrm{in}}^*+\omega\frac{c_1}{c_0}\,,\label{eq:app-A-out}\\
\mathcal{B}_{\mathrm{out}}&=\mathcal{B}_{\mathrm{in}}^*+\frac{1}{c_0}\Bigl[\omega^2c_2-\omega c_1\Bigl(\mathcal{A}_{\mathrm{in}}+\frac{i}{2}\Bigr)\Bigr]\,,\label{eq:app-B-out}
\end{align}

In the above equation, the coefficients in the large-$r$ expansion of $\eta=c_0+c_1/r+c_2/r^2+\mathcal{O}(r^{-3})$ of the determinant in Eq.~\eqref{eq:eta} appear. Here $c_0=\mathfrak c_0$, given in Eq.~\eqref{eq:frak_c0}, with $\sum_i r_i=(2-\alpha_{51})M$, and
\begin{align}
c_1={}&-8ia\bigl[a(\lambda-3)\omega-\lambda m\bigr]+24i\alpha_{52}M^2\omega\,,\label{eq:app-c1}\\
c_2={}&-24iaM(a\omega-m)+12a^2\bigl[1-2(a\omega-m)^2\bigr]\nonumber\\
&+12ia\alpha_{51}M(a\omega-m)+54i\alpha_{53}M^3\omega\nonumber\\
&+12\alpha_{52}M^2\,.\label{eq:app-c2}
\end{align}
The coefficients $\mathcal{C}_{\mathrm{in/out}}$ at the cubic order follow in the same way and depend on the deformation parameters up to $\alpha_{54}$.

Near the horizon, we similarly include higher-order corrections to both the ingoing and outgoing solutions,
\begin{align}
X^{\mathrm{in/out}}_{r_1}\sim{}& e^{\mp ipr_*}\Bigl[1+\sum_{j\geq1}\mathcal{G}^{\mathrm{in/out}}_j\,(r-r_1)^j\Bigr]\,.
\label{eq:app-X-hor}
\end{align}
We find the coefficients $\mathcal{G}^{\mathrm{in/out}}_j$ in a similar way by substituting Eq.~\eqref{eq:app-X-hor} into Eq.~\eqref{eq:GSN} and expanding in powers of $(r-r_1)$, and solving the SN equation order by order.
\section{Source term for the inhomogeneous radial equation}
\label{app:source}
In this appendix, we present the source term $\slmw{T}$ of the inhomogeneous radial equation~\eqref{eq:Teuk_InHom}. The form is identical to that of the Teukolsky equation with a Kerr spacetime background~\cite{Teukolsky:1973ha,Breuer1975,Hughes:1999bq}, and the dependence on the PK function enters only through the replacement $\Delta_K \to A_5$, which is due to the fact that the construction of Refs.~\cite{Breuer1975,Hughes:1999bq} is valid for a general type-D background. Following the approach of Refs.~\cite{Breuer1975,Hughes:1999bq}, we have
\be\label{eq:Tlmw_source}
\slmw{T}(r)=4\int d\Omega\, dt\,\frac{\Sigma}{\rho^4}\lb B_2'+B_2'^{*}\rb\,\slmw{S}(\theta)\,e^{-im\phi}e^{i\omega t}\,,
\ee
where
\ba
B_2' &=& -\frac{\rho^8\bar\rho}{2}L_{-1}\!\left[\rho^{-4}L_0\lb\rho^{-2}\bar\rho^{-1}T_{nn}\rb\right]\nonumber\\
&&+\frac{A_5^2\rho^8\bar\rho}{2\sqrt2}L_{-1}\!\left[\rho^{-4}\bar\rho^2 J_+\lb\rho^{-2}\bar\rho^{-2}A_5^{-1}T_{n\bar m}\rb\right]\,,\qquad\\
B_2'^{*} &=& \frac{A_5^2\rho^8\bar\rho}{2\sqrt2}J_+\!\left[\rho^{-4}\bar\rho^2 A_5^{-1}L_{-1}\lb\rho^{-2}\bar\rho^{-2}T_{n\bar m}\rb\right]\nonumber\\
&&-\frac{A_5^2\rho^8\bar\rho}{4}J_+\!\left[\rho^{-4}J_+\lb\rho^{-2}\bar\rho T_{\bar m\bar m}\rb\right]\,,
\ea
with $\rho=-(r-ia\cos\theta)^{-1}$, $\bar\rho=-(r+ia\cos\theta)^{-1}$, and the operators
\be
J_+=\partial_r+\frac{iK}{A_5}\,,\quad
L_s=\partial_\theta+m\csc\theta-a\omega\sin\theta+s\cot\theta\,,
\ee
where $K=-am+(r^2+a^2)\omega$. The quantities $T_{nn}$, $T_{n\bar m}$, and $T_{\bar m\bar m}$ are the projections of the stress-energy tensor of the secondary object in point particle approximation onto the tetrad considered in Sec.~\ref{sec:teuk_formalism}, i.e., $T_{nn}=T^{\alpha\beta}n_\alpha n_\beta$, etc., with
\be\label{eq:Tab}
T^{\alpha\beta}=\mu\,\frac{u^\alpha u^\beta}{\Sigma\sin\theta\,\dot t}\,\delta[r-r(t)]\,\delta[\theta-\theta(t)]\,\delta[\phi-\phi(t)]\,.
\ee
Here $\dot t\equiv dt/d\tau$. 

Next, we consider a circular orbit with radius $r_0$ and write $T_{ab}=C_{ab}\,\delta(r-r_0)\,\delta[\theta-\theta(t)]\,\delta[\phi-\phi(t)]/\sin\theta$, from which we can extract
\begin{subequations}
\ba
\label{eq:Cterms1}
C_{nn} &=& \frac{\mu}{4\Sigma^3\dot t}\left[\hat E(r^2+a^2)-aM\hat L_z\right]^2\,,\\
C_{n\bar m} &=& \frac{\mu\rho}{2\sqrt2\,\Sigma^2\dot t}\left[\hat E(r^2+a^2)-aM\hat L_z\right]\nonumber\\
&&\times\left[i\sin\theta\lb a\hat E-\frac{M\hat L_z}{\sin^2\theta}\rb+\Theta\right]\,,\\
C_{\bar m\bar m} &=& \frac{\mu\rho^2}{2\Sigma\dot t}\left[i\sin\theta\lb a\hat E-\frac{M\hat L_z}{\sin^2\theta}\rb+\Theta\right]^2\,,
\label{eq:Cterms2}
\ea
\end{subequations}
where $\hat E\equiv E/\mu$ and $\hat L_z\equiv L_z/(\mu M)$ are the dimensionless energy and $z$ component of the angular momentum of the secondary, and $\Theta\equiv\Sigma\,d\theta/d\tau$, which vanishes for the equatorial orbits considered here. Using Eqs.~\eqref{eq:Cterms1}--\eqref{eq:Cterms2} in Eq.~\eqref{eq:Tlmw_source}, integrating by parts and simplifying, the source can be written in the convenient form
\ba\label{eq:Tlmw_final}
\slmw{T}(r) &=& \int dt\,e^{i[\omega t-m\phi(t)]}\,A_5^2\Big\{\big[A_{nn0}+A_{n\bar m0}\nonumber\\
&&+A_{\bar m\bar m0}\big]\,\delta(r-r_0)\nonumber\\
&&+\,\partial_r\!\left[\lb A_{n\bar m1}+A_{\bar m\bar m1}\rb\delta(r-r_0)\right]\nonumber\\
&&+\,\partial_r^2\!\left[A_{\bar m\bar m2}\,\delta(r-r_0)\right]\Big\}\,,
\ea
with the coefficients
\ba
A_{nn0} &=& -\frac{2\rho^{-3}\bar\rho^{-1}C_{nn}}{A_5^2}\Big[L_1^\dagger L_2^\dagger S\nonumber\\
&&+2ia\rho\sin\theta\,L_2^\dagger S\Big]\,,\\
A_{n\bar m0} &=& -\frac{2\sqrt2\,\rho^{-3}C_{n\bar m}}{A_5}\bigg[\lb\frac{iK}{A_5}-\rho-\bar\rho\rb L_2^\dagger S\nonumber\\
&&+\lb\frac{iK}{A_5}+\rho+\bar\rho\rb ia\sin\theta\,S(\rho-\bar\rho)\bigg]\,,\nonumber\\
&&\\
A_{\bar m\bar m0} &=& S\rho^{-3}\bar\rho C_{\bar m \bar m}\bigg[\lb\frac{K}{A_5}\rb^2+2i\rho\frac{K}{A_5}\nonumber \\
&&+i\,\partial_r\!\lb\frac{K}{A_5}\rb\bigg]\,,\\
A_{n\bar m1} &=& -\frac{2\sqrt2\,\rho^{-3}C_{n\bar m}}{A_5}\left[L_2^\dagger S+ia\rho\sin\theta(\rho-\bar\rho)S\right]\,, \nonumber \\
\\
A_{\bar m\bar m1} &=& 2S\rho^{-3}\bar\rho\,C_{\bar m\bar m}\lb\rho-\frac{iK}{A_5}\rb\,,\\
A_{\bar m\bar m2} &=& -S\rho^{-3}\bar\rho\,C_{\bar m\bar m}\,,
\ea
where $S\equiv\slmw{S}[\theta(t)]$ and $L_s^\dagger=\partial_\theta-m\csc\theta+a\omega\sin\theta+s\cot\theta$. For circular equatorial orbits, the worldline reduces to $r=r_0$, $\theta=\pi/2$, $\phi=\Omega t$. Consequently, the spectrum is discrete with $\omega=m\Omega$ in Eq.~\eqref{eq:Tlmw_final}.
\section{Conserved Quantities: Mass and Angular Momentum}\label{app:komar}
In this appendix, we compute the mass and angular momentum of the PK spacetime. Since the PK spacetime is stationary, axisymmetric, and asymptotically flat, a natural choice is the Komar integrals associated with Killing vectors. Let $K^\mu$ and $R^\mu$ denote the timelike and rotational Killing vectors, respectively. The Komar energy and angular momentum associated with them can be expressed as~\cite{Wald1984,Poisson2004}
\begin{align}
E &=
\frac{1}{4\pi}
\int_\Sigma d^3x\,\sqrt{\gamma}\,
n_\mu \nabla_\nu \nabla^\mu K^\nu
\nonumber\\
&=
\frac{1}{4\pi}
\oint_{\partial\Sigma}
d^2x\,\sqrt{\gamma^{(2)}}\,
n_\mu \sigma_\nu \nabla^\mu K^\nu,
\label{eq:KomarEnergy}
\end{align}
and
\begin{align}
J &=
-\frac{1}{8\pi}
\int_\Sigma d^3x\,\sqrt{\gamma}\,
n_\mu \nabla_\nu \nabla^\mu R^\nu
\nonumber\\
&=
-\frac{1}{8\pi}
\oint_{\partial\Sigma}
d^2x\,\sqrt{\gamma^{(2)}}\,
n_\mu \sigma_\nu \nabla^\mu R^\nu.
\label{eq:KomarAngularMomentum}
\end{align}
where $\Sigma$ is a hypersurface of constant time $t$ while $n^\mu$ is the future-directed unit vector normal to $\Sigma$. $\partial\Sigma$ denotes its two-dimensional boundary and $\sigma^\mu$ is the outward-pointing unit normal to $\partial\Sigma$. Here, $\gamma$ and $\gamma^{(2)}$ denote the determinants of the induced metrics on the three-dimensional hypersurface $\Sigma$ and its two-dimensional boundary $\partial\Sigma$, respectively.

For a stationary axisymmetric spacetime containing a $t$--$\phi$ cross term, the hypersurface normal can be written as
$
n^\mu
=
A\left(\frac{\partial}{\partial t}\right)^\mu
+
B\left(\frac{\partial}{\partial\phi}\right)^\mu,
\label{eq:normal}
$
where the coefficients $A$ and $B$ are determined by imposing
$n^\mu n_\mu=-1$ together with the orthogonality condition between
$n^\mu$ and the spatial hypersurface, i.e., $n_{\mu}\left(\partial_{\phi}\right)^{\mu}=0$. Here, we choose $\partial\Sigma$ to be a surface of constant radius. Since the induced metric on this surface is diagonal, its unit normal is purely radial and we can write
$
\sigma^\mu
=
C\left(\frac{\partial}{\partial r}\right)^\mu,
\label{eq:radialnormal}
$
where the normalization constant $C$ satisfies
$\sigma^\mu\sigma_\mu=1$.

Choosing $t$ and $\phi$ as Killing coordinates, the Killing vectors associated with time translations and rotations can be expressed as
$
K^\mu\equiv(1,0,0,0),
$
 and
$
R^\mu\equiv(0,0,0,1).
$
Substituting these along with the choice of unit normals $n^{\mu}$ and $\sigma^{\mu}$ into Eqs.~(\ref{eq:KomarEnergy}) and
(\ref{eq:KomarAngularMomentum}) gives the conserved energy and angular momentum of the PK spacetime,
\begin{align}
E &=\left(1-\frac{\alpha_{51}}{2}\right)M,
\\
J &=\left(1-\frac{\alpha_{51}}{2}\right)Ma.
\end{align}
These expressions agree with those obtained independently from the asymptotic expansion of the metric components $g_{tt}$ and $g_{t\phi}$~\cite{Carson:2020dez}. The leading-order PK correction rescales both the mass and angular momentum by the same factor, while leaving the spin parameter
$
a=\frac{J}{E}
$
unchanged at this order.
\section{Rate of change of horizon area for a PK black hole}
\label{app:horizon_area}
In this appendix, we derive the rate of change of the horizon area of a PK BH in terms of the perturbed Weyl scalar $\Psi_0^{(1)}$. We follow the calculation of Hawking and Hartle~\cite{Hawking:1972hy} for Kerr, which was used by Teukolsky and Press~\cite{Teukolsky:1974yv}. The result provides the second expression for $d^2A/dt\,d\Omega$ needed in the horizon-flux calculation in Eq.~\eqref{eq:dA_Psi0_main}.

We first fix a tetrad $(l_\hh,n_\hh,m_\hh,\bar m_\hh)$ where the vector $l_\hh$ is tangent to a null geodesic generator of the horizon, so the spin coefficient $\kappa=0$~\cite{Chandrasekhar:1985kt}. We also take $m_\hh$ to be parallel transported along the null geodesic generator, which implies $l_{\hh}^{\mu}\nabla_{\mu}m_{\hh}^{\nu}=0$ and makes $\epsilon$ real. The generators are twist-free, so $\rho$ is real as well. With these choices, two of the NP equations become
\ba
D\rho&=&\rho^2+\sigma\bar\sigma+2\epsilon\rho\,,\label{eq:DrhoHor}\\
D\sigma&=&2\rho\sigma+2\epsilon\sigma+\Psi_0\,.\label{eq:DsigmaHor}
\ea

When the time $t$ is a parameter along $l_\hh$ and normalized such that $l_\hh^{\mu}\nabla_{\mu}t=1$, the area changes as~\cite{Hawking:1972hy,Hartle:1973zz}
\be\label{eq:dAdttorho}
\frac{dA}{dt}=-2\int\rho\, dA\,.
\ee
To rewrite this equation further, we next expand Eq.~\eqref{eq:DrhoHor} about the stationary background. On the horizon, $\sigma^{(0)}=\rho^{(0)}=0$, so at first order~\footnote{In Eq.~\eqref{eq:DrhoHor}, we have dropped the background Ricci term $\Phi_{00}$, which vanishes for a PK metric. We also assume that $\Phi_{00}$ vanishes on the horizon up to second order in the perturbation, i.e., no matter or  additional field flows into the horizon to this order.}
\be
D\rho^{(1)}=\frac{d\rho^{(1)}}{dt}=2\epsilon_\hh\rho^{(1)}\,,
\ee
where $\epsilon_\hh$ is the background value of $\epsilon$ on the horizon. $\rho^{(1)}$ is expected to be periodic and the only possible solution to the above equation with such a feature is $\rho^{(1)}=0$~\cite{Hawking:1972hy}. Thus, using this in Eq.~\eqref{eq:DrhoHor} and expanding to second order in perturbation, we find
\be
\frac{d\rho^{(2)}}{dt}=|\sigma^{(1)}|^2+2\epsilon_\hh\rho^{(2)}\,.
\ee
Solving the above equation for $\rho^{(2)}$ and substituting into Eq.~\eqref{eq:dAdttorho}, we find
\be
\frac{dA}{dt}=\frac{1}{\epsilon_\hh}\int|\sigma^{(1)}|^2 dA-\frac{1}{\epsilon_\hh}\frac{d}{dt}\int\rho^{(2)}dA\,.
\ee
For a stationary perturbation, the second term averages to zero.  $\sigma^{(1)}$ alone then sets the growth of the area. Since the area element on the horizon is $dA=(r_1^2+a^2)\,d\Omega$, the rate per unit solid angle is
\be\label{eq:dAdttosigma}
\frac{d^2A}{dt\,d\Omega}=\frac{r_1^2+a^2}{\epsilon_\hh}\,|\sigma^{(1)}|^2\,.
\ee

To evaluate Eq.~\eqref{eq:dAdttosigma}, we now adopt a set of tetrads with the properties of Hartle-Hawking tetrads in terms of PK metric functions. Following Refs.~\cite{Teukolsky:1973ha,Teukolsky:1974yv}, we start from the Kinnersley-type tetrad used to derive the Teukolsky equation and transform to ingoing coordinates $(v,r,\theta,\tilde\phi)$:
\be
dv=dt+dr_*\,,\qquad d\tilde\phi=d\phi+\frac{a}{r^2+a^2}\,dr_*\,.
\ee
A type-III rotation with $\Lambda=A_5/[2(r^2+a^2)]$ then gives the Hartle-Hawking tetrad,
\ba
l_\hh^{\mu}&=&\left[1,\frac{A_5}{2(r^2+a^2)},0,\frac{a}{r^2+a^2}\right],\\
n_\hh^{\mu}&=&\left[0,-\frac{r^2+a^2}{\Sigma},0,0\right],\\
m_\hh^{\mu}&=&\frac{1}{\sqrt2\,(r+ia\cos\theta)}\left[ia\sin\theta,0,1,\frac{i}{\sin\theta}\right].
\ea
The spin coefficient $\epsilon$ vanishes in the Kinnersley-type tetrad [Eq.~\eqref{eq:background_identities1}], but the rotation makes it nonzero:
\be\label{eq:epsilonHH}
\epsilon_\hh=\frac{(r^2+a^2)A_5'-2rA_5}{4(r^2+a^2)^2}\,.
\ee
On the horizon, $A_5(r_1)=0$, so $\epsilon_\hh=A_5'(r_1)/[4(r_1^2+a^2)]$. For Kerr, this reduces to $\sqrt{M^2-a^2}/(4Mr_+)$.

Next, we relate the shear to $\Psi_0$. On the horizon, $l_\hh^r=0$, so $D=\partial_v+\omega_{\mathrm H}\partial_{\tilde\phi}$, with $\omega_{\mathrm H}=a/(r_1^2+a^2)$. $\sigma^{(1)}$ depends on $v$ and $\tilde\phi$ near the horizon as $e^{-i\omega v+im\tilde\phi}$, hence $D\sigma^{(1)}=-ip\,\sigma^{(1)}$ with $p$ given in Eq.~\eqref{eq:pDef}. Since $\rho^{(0)}=0$, the first-order perturbation of Eq.~\eqref{eq:DsigmaHor} gives
\be\label{eq:sigmaHH}
\sigma^{(1)}=-\frac{\Psi_{0,\hh}^{(1)}}{2\epsilon_\hh+ip}\,.
\ee
The above result agrees with Ref.~\cite{Teukolsky:1974yv} in the Kerr limit. Here $\Psi_{0,\hh}^{(1)}$ is computed in the Hartle-Hawking tetrad, and follows from $\Psi_0^{(1)}$ in the Kinnersley-type tetrad through the same rotation, $\Psi_0\to\Lambda^2\Psi_0$:
\be\label{eq:PsiHHtoPsi}
\Psi_{0,\hh}^{(1)}=\frac{A_5^2}{4(r^2+a^2)^2}\,\Psi_0^{(1)}\,.
\ee

Finally, combining Eqs.~\eqref{eq:dAdttosigma}, \eqref{eq:sigmaHH}, and \eqref{eq:PsiHHtoPsi}, we obtain the area change in terms of $\Psi_0^{(1)}$ as
\be\label{eq:dA_Psi0}
\frac{d^2A}{dt\,d\Omega}=\lim_{r\to r_1}\frac{A_5^4\,|\Psi_0^{(1)}|^2}{16\,\epsilon_\hh\,(r_1^2+a^2)^3\,(4\epsilon_\hh^2+p^2)}\,.
\ee
Together with Eq.~\eqref{eq:dAtodE}, Eq.~\eqref{eq:dA_Psi0} determines the energy flux through the horizon.
\section{Truncation error in GW fluxes}\label{app:trunc}
In this appendix, we estimate the possible error in our computation of GW fluxes due to the truncation of modes. We first consider the cases of Kerr BHs with $l_{\max}=11$ and $l_{\max}=12$ in Eq.~\eqref{eq:normalized_flux}. We compute the fractional truncation error as $\Delta^\mathrm{tr}=(\m F_{11}-\m F_{12})/(\m F_{11})$, where $\m F_{n}$ denotes normalized flux (see Eq.~\eqref{eq:normalized_flux} for the definition) computed up to $l_{\max}=n$. We consider three distinct spins of $\hat a=0.1$, $0.5$, and $0.9$ and consider the secondary in the Kerr case at ISCO and compute the truncation errors, which we present in Table~\ref{Table:Trunc11}. The fractional truncation error is larger for a higher spin, which suggests adopting a higher cut-off for $l$ modes for such spins. Additionally, we list the fractional difference $\Delta^\mathrm{PK}$ of these Kerr cases with corresponding braneworld BH cases with dimensionless tidal charge $Q=10^{-4}$. The braneworld cases are evaluated with $l_{\max}=11$ and at orbital frequency same as that of the corresponding Kerr case. In the case of small non-Kerr parameters, we need to consider a sufficiently high $l_{\max}$ so that the non-Kerr deviation in fluxes is not dominated by mode truncation error. We find that, for $Q=10^{-4}$, and spin $\hat a=0.1$, $\Delta^\mathrm{PK}$ is an order of magnitude larger than $\Delta^\mathrm{tr}$, while the two errors become comparable for $\hat a = 0.5$ and the truncation one becomes larger than the PK one for $\hat a =0.9$. Taking this analysis as a motivation, in this paper, we implement $\hat a=0.1$ and $l_{\max}=11$ to find constraints on example beyond-Kerr BHs.
\begin{table}[H]
    \centering
    \begin{tabular}{|c|c|c|c|c|c|}
    \hline
        $\hat a$ & $r_\mathrm{ISCO}$ &$\Omega_\mathrm{ISCO}$ & $\m F$& $\Delta^\mathrm{tr}(\m F)$ & $\Delta^\mathrm{PK}(\m F)$\\ \hline
        0.1 & 5.6693 & 0.07354 & $1.204\times 10^{-3}$ & $2.5\times 10^{-6}$ & $3.3\times 10^{-5}$\\ \hline
        0.5 & 4.2330 & 0.1086 & $4.117\times 10^{-3}$ & $1.8\times 10^{-5}$ & $5.0\times 10^{-5}$\\ \hline
        0.9 & 2.3209 & 0.2254 & $3.518\times 10^{-2}$ & $5.8\times 10^{-4}$ & $1.6\times 10^{-4}$\\ \hline
    \end{tabular}
    \caption{Kerr mode truncation error ($\Delta^\mathrm{tr}(\m F)$) and non-Kerr deviation ($\Delta^\mathrm{PK}(\m F)$) in fluxes for $l_{\max}=11$ for various spin. }
    \label{Table:Trunc11}
\end{table}
\bibliography{pk}
\end{document}